\documentclass[aps,prl,reprint,amsmath,amssymb,floatfix]{revtex4-2}
\usepackage[T1]{fontenc}

\usepackage{graphicx,xcolor,booktabs}
\definecolor{teal}{HTML}{00786F}
\usepackage[colorlinks=true,citecolor=teal,linkcolor=teal,urlcolor=teal]{hyperref}
\hypersetup{pdfauthor={Sina Soleimanikahnoj},pdftitle={Suppressing Coherent Errors in Transmon Cluster-State Preparation with Synthetic Gauge Flux}}
\newcommand{\ket}[1]{\lvert #1\rangle}

\newcommand{\cz}{\mathrm{CZ}}
\newcommand{\var}{\operatorname{Var}}
\newcommand{\ii}{\mathrm{i}}
\begin{document}
\title{Suppressing Coherent Errors in Transmon Cluster-State Preparation with~Synthetic~Gauge~Flux}
\author{Sina Soleimanikahnoj}
\noaffiliation
\date{December 26, 2026}
\begin{abstract}
In transmon lattices, four layers of controlled-$Z$ (CZ) gates can prepare a cluster state with any number of qubits, but small errors on individual qubit bonds accumulate as the lattice grows. We propose to prepare the cluster state by entangling all neighboring qubits simultaneously with exchange and two-mode squeezing. Shifting the phase of both drive tones by $180^\circ$ on selected qubit bonds puts $\pi$ flux through every four-qubit square, so that coherent errors from virtual transitions to higher levels partially cancel. At fixed drive strength, this removes 71\% of the leading coherent loss in large arrays, compared with driving every bond with the same phase. For $T_1=50\,\mu$s and $T_2=62\,\mu$s, we predict square clusters of up to 169 qubits at 80\% fidelity with our $\pi$-flux protocol, compared with 100 qubits when the CZ layer duration is chosen to minimize gate error.
\end{abstract}
\maketitle
\nocite{briegel,raussendorf,cao,jiang,tanamoto,you,poletto,roth}

\onecolumngrid
\noindent\begin{minipage}{\textwidth}
\makeatletter\def\@captype{figure}\makeatother
\begin{minipage}[c]{0.61\textwidth}
\includegraphics[width=\textwidth]{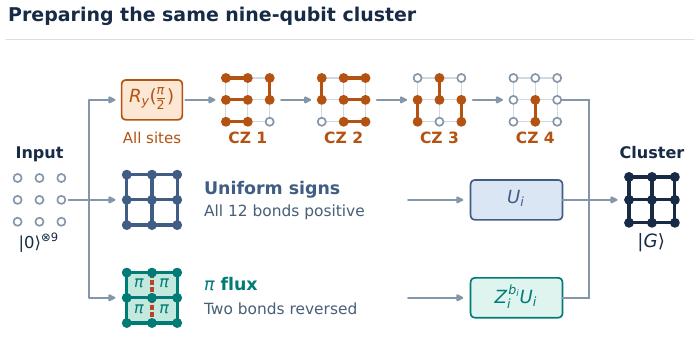}
\end{minipage}\hfill
\begin{minipage}[c]{0.365\textwidth}
\caption{\label{fig:routes}Three ways to prepare the same cluster state $\ket{G}$ on a $3\times3$ lattice of transmons. Top: the conventional route rotates every qubit and then applies controlled-$Z$ (CZ) gates in four layers. Middle and bottom: our proposal drives exchange and two-mode squeezing of equal strength, both demonstrated with transmons~\cite{liang}, on all bonds in one simultaneous pulse, then rotates each qubit by $U_i$, a Hadamard followed by a $z$ rotation. With uniform signs (middle), the drive tones have the same phase on every bond. With $\pi$ flux (bottom), both tones are shifted by $\pi$ on the two dashed red bonds, which puts $\pi$ flux through every square. This gives the same $\ket{G}$ when the final rotation is $Z_i^{b_i}U_i$, where $b_i=1$ if qubit $i$ touches an odd number of reversed bonds and $b_i=0$ otherwise.}
\end{minipage}
\end{minipage}\par\medskip
\twocolumngrid
\clubpenalty=10000
\widowpenalty=10000

In measurement-based quantum computing, a two-dimensional cluster state is a universal resource: any quantum circuit can be run on it by single-qubit measurements alone~\cite{briegel,raussendorf}.

To prepare a cluster state on a superconducting processor, one usually initializes each qubit in $\ket{+}$ and applies a controlled-$Z$ (CZ) gate to each pair of neighbors~\cite{cao,jiang}. Each interior qubit on a square lattice has four neighbors. In the standard protocol it pairs with one neighbor per layer. Gates on disjoint pairs run in parallel, so four layers of CZ gates cover every bond exactly once [top route in Fig.~\ref{fig:routes}]. With fixed gate durations, preparation takes the same time regardless of lattice size. However, small errors per bond accumulate as the lattice grows, reducing the fidelity of the entire cluster. For 57 qubits, Jiang \textit{et al.} measured a readout-corrected fidelity of 60.82\% with three CZ layers and 51.04\% after adding a fourth (Supplementary Tables V and VI of Ref.~\cite{jiang}).

\begin{figure*}[t]
\includegraphics[width=\textwidth]{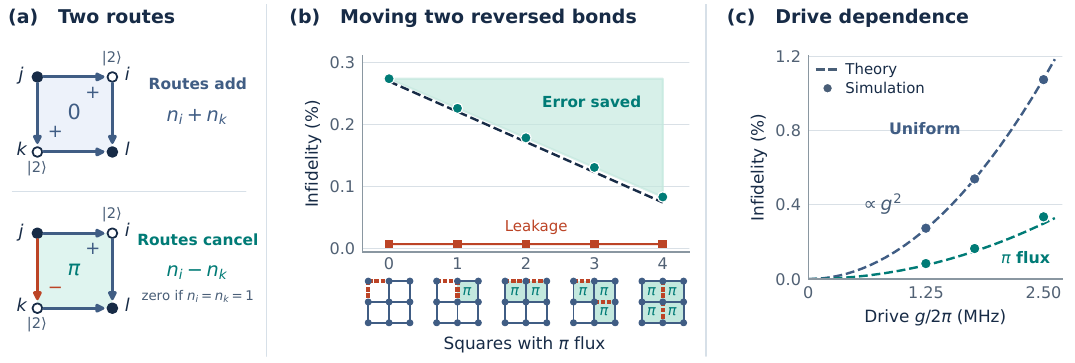}
\caption{\label{fig:count}Interference at fixed pulse area. (a) If corner $i$ is excited, the drive on bond $ij$ can lift it to $\ket{2}$ and the drive on bond $il$ can bring it back, which couples $j$ and $l$ with sign $s_{ij}s_{il}$. Corner $k$ couples them in the same way. With in-phase drives (top) the two couplings add, $\propto n_i+n_k$. Shifting the phase of both drive tones on the red bond $jk$ by $\pi$ (bottom) gives $\pi$ flux, and the coupling becomes $\propto n_i-n_k$ [Eq.~(\ref{eq:path})], which vanishes when $i$ and $k$ are both excited, thereby suppressing the coherent error [Eq.~(\ref{eq:flux})]. (b) Moving two reversed bonds gives zero to four squares with $\pi$ flux. Circles give the simulated coherent infidelity at drive strength $g/2\pi=1.25$ MHz and sequence time 128 ns, including the leakage (squares). Shading marks the error removed relative to zero flux. (c) Coherent infidelity against drive. Dashed lines give Eqs.~(\ref{eq:var}) and (\ref{eq:flux}) without fitting.}
\end{figure*}

Ising interactions ($XX$) commute even on bonds that share a qubit, so one pulse can entangle the entire lattice~\cite{briegel,tanamoto,you}. In transmons, equal exchange and two-mode squeezing~\cite{poletto} produce this interaction in the qubit subspace~\cite{roth,liang}. Driving every bond in phase and then rotating each qubit creates the cluster state [middle route in Fig.~\ref{fig:routes}]. Stronger driving shortens exposure to decoherence but also increases the amplitude for the drive on one bond to lift an excited qubit to its second excited state, $\ket{2}$, and for the drive on another bond to bring it back. Such a virtual transition can leave a coherent error even when the final leakage is small. As the lattice grows, these errors accumulate and reduce the fidelity. Randomized compiling turns coherent errors into random ones~\cite{wallman}. Other methods suppress them through equivalent gate sequences~\cite{debroy,zhang}, Walsh modulation within multiqubit gates~\cite{hayes}, or shaped pulses for parallel gates~\cite{figgatt}.

Here we make these errors cancel within the pulse itself. In a square lattice, many of them can happen along two different routes around a square: two opposite corners couple through either of the other two corners [Fig.~\ref{fig:count}(a)]. With in-phase drives on all bonds, the two routes have the same sign and interfere constructively. Shifting the phase of both drive tones by $\pi$ on one bond of the square flips the sign of one route, so they interfere destructively. Compared with in-phase drives, the pulse still prepares the same cluster state, up to known single-qubit $Z$ operations that can be applied afterwards or tracked in software. This phase shift acts as a synthetic $\pi$ flux through the square~\cite{liu,roushan,rosen}, and programmable drive phases~\cite{liang} can set it on every square at once [bottom route in Fig.~\ref{fig:routes}]. A $\pi$ flux through every square minimizes the leading coherent loss. In large arrays, this loss per bond is 71.2\% lower than with uniform phases at the same drive strength and duration. We can therefore use a stronger drive and a shorter pulse. The fidelity still decays exponentially with lattice size, but more slowly.

\textit{Equivalent entangling pulses.}---For a graph $G$ with $N$ sites and a set $E$ of $M$ bonds we start in the vacuum and target $\ket{G}=\prod_{(ij)\in E}\cz_{ij}\ket{+}^{\otimes N}$. Parametric modulation at $\omega_i-\omega_j$ produces exchange between qubits $i$ and $j$~\cite{rosen,roth,liang}, and modulation at $\omega_i+\omega_j$ produces two-mode squeezing~\cite{roth,liang}. We model the slow terms in the rotating frame with transmon ladder operators~\cite{koch} ($\hbar=1$),
\begin{align}
 H={}&\sum_i[\alpha n_i(n_i-1)/2+\delta_i n_i]\nonumber\\
 &+g\sum_{(ij)\in E}s_{ij}(a_i+a_i^\dagger)(a_j+a_j^\dagger),
 \label{eq:lab}
\end{align}
where $n_i=a_i^\dagger a_i$ and $g>0$. The bond sign $s_{ij}=\pm1$ is set by the modulation phases: shifting the phase of both drive tones on a bond by $\pi$ changes $s_{ij}$ from $+1$ to $-1$, and we call such a bond reversed. Equation~(\ref{eq:lab}) assumes that both drives also move an excitation from level 1 to level 2, with the harmonic matrix element $\langle2\rvert a^\dagger\ket{1}=\sqrt2$. The error we cancel comes from these transitions, so its size depends on this assumption, which must be checked for a given coupler. In the qubit subspace, exchange $a_i^\dagger a_j+a_i a_j^\dagger$ gives $(XX+YY)/2$ and two-mode squeezing $a_i^\dagger a_j^\dagger+a_i a_j$ gives $(XX-YY)/2$. With equal strength and the same sign for both drives on a bond, the drives cancel $YY$ and leave $s_{ij}gX_iX_j$, the desired Ising interaction. Opposite signs give $YY$, which anticommutes with adjacent $XX$ bonds.

Driving all bonds together gives the interaction $gK_s$ in the qubit subspace, with $K_s=\sum_{(ij)\in E}s_{ij}X_iX_j$, where $s=(s_{ij})$ denotes the full set of bond signs, the sign pattern. All terms commute, so a pulse of duration $\tau=\pi/(4g)$ entangles the whole lattice at once, and a Hadamard and a $z$ rotation on each qubit then give the cluster state. Reversing the drive phase on some bonds gives the same final cluster state: it only adds known $Z$ gates on some qubits at the end, which can be applied together with the final rotations or tracked in software (Sec.~S2 of the Supplemental Material~\cite{supplement}).

\textit{Which error cancels?}---We set $\delta_i=3k_i g^2/\alpha$, where $k_i$ is the number of neighbors of qubit $i$, to cancel the frequency shift from virtual transitions, averaged over the states of the neighbors (Sec.~S1 of the Supplemental Material~\cite{supplement}). For $g/|\alpha|\ll1$, eliminating the second excited levels gives the effective Hamiltonian of the qubits,
\begin{align}
H_{\rm eff}={}&\underbrace{gK_s}_{\text{ideal}}+\underbrace{(g^2/\alpha)\,h_s}_{\text{error}},\nonumber\\
h_s={}&\sum_i k_i n_i-2\sum_{(ij)\in E}n_i n_j\nonumber\\
 &-4\sum_i n_i\!\sum_{\substack{j<l\\j,l\in\mathcal N(i)}}s_{ij}s_{il}X_jX_l
 \label{eq:h2}
\end{align}
where $\mathcal N(i)$ is the set of neighbors of $i$ and $n_i=(1-Z_i)/2$, equal to $a_i^\dagger a_i$ in the qubit subspace. Only the last term depends on the bond signs. If qubit $i$ is excited, the drive on bond $ij$ can lift it to its second excited state and the drive on bond $il$ can bring it back. This couples two of its neighbors, $j$ and $l$, which are not neighbors of each other, with sign $s_{ij}s_{il}$. In a square $ijkl$ [Fig.~\ref{fig:count}(a)], $j$ and $l$ are coupled this way through both $i$ and $k$. Since every bond sign squares to one, the two terms of the last sum in Eq.~(\ref{eq:h2}) centered on $i$ and $k$ combine to
\begin{equation}
 -4s_{ij}s_{il}(n_i+\Phi_p n_k)X_jX_l ,
 \label{eq:path}
\end{equation}
where $\Phi_p=s_{ij}s_{jk}s_{kl}s_{li}=\prod_{e\in\partial p}s_e$ is the product of the four bond signs around the square. With $\Phi_p=+1$ (zero flux) the two routes add. Shifting the phase of both drive tones on bond $jk$ by $\pi$ gives $\Phi_p=-1$ ($\pi$ flux), and the two terms in Eq.~(\ref{eq:path}) cancel when $i$ and $k$ are both excited. The same two-route interference underlies Aharonov--Bohm caging~\cite{vidal}, observed with transmons~\cite{martinez}. In the language of Ising models, $\Phi_p=-1$ marks a frustrated square~\cite{toulouse}, and $\pi$ flux in every square is the fully frustrated pattern~\cite{villain}. Shifting the phase of qubit $i$ by $\pi$, that is, replacing $a_i$ by $-a_i$ in Eq.~(\ref{eq:lab}), reverses the sign of every bond at that qubit, changes the target only by a known $Z$ and leaves the error unchanged. The bond signs are therefore a gauge choice, and only their products around closed loops, the fluxes, are physical~\cite{ranzani}.

\textit{A local flux law.}---The terms of Eq.~(\ref{eq:path}) cancel only when $i$ and $k$ are both excited, and the pulse keeps changing which qubits are excited. To find how much error remains over a whole pulse, we expand in $g/|\alpha|$, about 0.01 at our drives. In the interaction picture of the ideal interaction $gK_s$, the error term $(g^2/\alpha)h_s$ of Eq.~(\ref{eq:h2}) gives the first-order correction $-\ii(g/\alpha)\bar h_s$ to the ideal evolution. Here $u=gt$ is the pulse area reached at time $t$, which runs from 0 to $\pi/4$ during the pulse, and
\begin{equation}
 \bar h_s=\int_0^{\pi/4}e^{\ii uK_s}h_se^{-\ii uK_s}\,du .
 \label{eq:hbar}
\end{equation}
Only the component orthogonal to the ideal final state lowers the coherent fidelity $F_c$, the fidelity without relaxation and dephasing. To leading order,
\begin{equation}
 1-F_c\simeq(g/\alpha)^2V(s),\qquad V(s)=\var_0(\bar h_s),
 \label{eq:var}
\end{equation}
where the variance is taken in the initial state $\ket{0}^{\otimes N}$, which stays unchanged in this picture. This projected calculation omits final leakage, finite bandwidth and rotation errors, which the simulations include. On a square lattice, $V(s)$ depends on the bond signs $s$ only through the flux of each four-qubit square (Sec.~S4 of the Supplemental Material~\cite{supplement}),
\begin{equation}
 V(s)=V_0+\sum_{p\ \mathrm{elementary}} w_p\Phi_p,
 \label{eq:flux}
\end{equation}
where neither $V_0$ nor $w_p$ depends on the bond signs. $V_0$ is set by the lattice size, and the weight $w_p$ of square $p$ by its distance from the edges of the lattice. The Supplemental Material~\cite{supplement} gives expressions for both at any lattice size [Eqs.~(S12) and (S14)]. Changing one square from zero to $\pi$ flux lowers $V(s)$ by $2w_p$. Every weight is positive, in the bulk and at the boundary, so $V(s)$ is smallest when every square has $\pi$ flux. Reversing the vertical bonds in every other column gives $\pi$ flux through every square at once. Figure~\ref{fig:count}(b) shows this on a $3\times3$ grid: the coherent infidelity $1-F_c$ drops as more squares get $\pi$ flux. On bipartite lattices without squares, including chains and honeycomb lattices, the signs have no effect at this order.

Far from the boundary of a lattice, $V(s)/M$ equals $V_0/M+w_p/2$ with uniform signs and $V_0/M-w_p/2$ with $\pi$ flux, where $V_0/M=4.630$ and $w_p=5.115$ (Sec.~S4 of the Supplemental Material~\cite{supplement}). By Eqs.~(\ref{eq:var}) and (\ref{eq:flux}), the leading contribution to the infidelity per bond, $(1-F_c)/M$, therefore falls from $7.19(g/\alpha)^2$ to $2.07(g/\alpha)^2$ at fixed drive, just by changing the flux through every square from zero to $\pi$. These numbers assume an ideal flat pulse, but $\pi$ flux still suppresses the coherent error with realistic pulse shapes. Suppose every bond carries the same nonnegative envelope $g(t)$, slow compared with $|\alpha|$, and the detunings follow it as $\delta_i(t)=3k_ig(t)^2/\alpha$. Then every $w_p$ in Eq.~(\ref{eq:flux}) stays positive, and $\pi$ flux on every square still minimizes the loss. The suppression using realistic pulses, here a sine-squared envelope with the same area and duration, is 71.4\%, against 71.2\% for the flat pulse (Sec.~S5 of the Supplemental Material~\cite{supplement}).

\textit{A fixed-duration test.}---Equation~(\ref{eq:flux}) can be tested on a $3\times3$ grid by giving its four squares $\pi$ flux one at a time. Every setting reverses exactly two bonds and only their placement changes [Fig.~\ref{fig:count}(b)], so the pulse and its duration stay the same. The four squares of the $3\times3$ grid all have the same weight $w_p$, so each additional square with $\pi$ flux should lower the coherent infidelity by the same step, $2w_p(g/\alpha)^2$, which is $4.87\times10^{-4}$ at $g/2\pi=1.25$ MHz and $|\alpha|/2\pi=200$ MHz. Simulations of the nine transmons, with three levels each and with every control pulse smoothed by a 100 MHz filter (300 MHz for the single-qubit drives), as limited bandwidth does in experiments (Sec.~S8 of the Supplemental Material~\cite{supplement}), show this staircase, with a step of $4.76\times10^{-4}$ [Fig.~\ref{fig:count}(b)]. The leakage, the population left outside the qubit levels at the end of the pulse, is part of $1-F_c$ but stays at $7.8\times10^{-5}$ in all five settings, so the drop comes entirely from coherent error suppression. Figure~\ref{fig:count}(c) repeats the comparison at three drives. Both coherent infidelities grow as $g^2$, as Eq.~(\ref{eq:var}) predicts, and with $\pi$ flux on all four squares the infidelity is about three times lower at every drive, or 2.5 times lower after separate detuning optimization (Sec.~S9 of the Supplemental Material~\cite{supplement}).

\begin{figure*}[t]
\includegraphics[width=\textwidth]{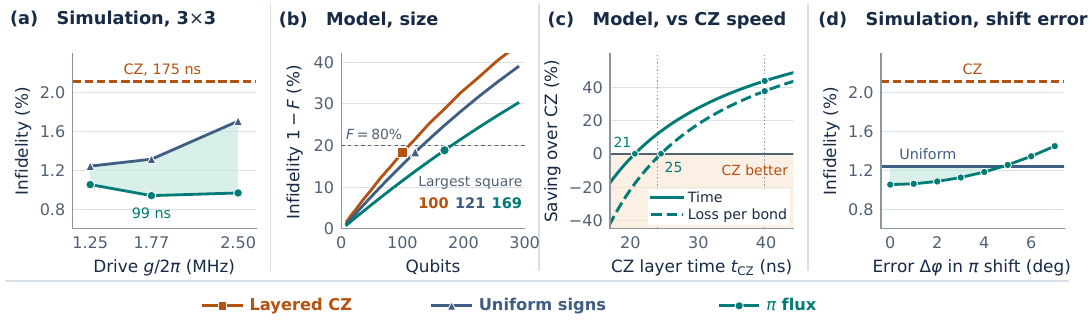}
\caption{\label{fig:results}The three protocols of Fig.~\ref{fig:routes} with relaxation and dephasing at $T_1=50\,\mu$s and $T_2=62\,\mu$s. Panels (a) and (d) are simulations of nine transmons; panels (b) and (c) are predictions of Eq.~(\ref{eq:budget}) for uniform signs and $\pi$ flux and of the CZ model of Sec.~S7 of the Supplemental Material~\cite{supplement}. (a) Infidelity against drive strength $g/2\pi$, including the final rotations. The dashed line is the simulated CZ protocol with $t_{\rm CZ}=39.8$ ns. (b) Infidelity of square clusters against their number of qubits, computed for each cluster including its edges, with uniform signs and $\pi$ flux at their optimal drives for an infinite lattice, $g_*/2\pi=1.14$ and 1.72 MHz, and CZ with $t_{\rm CZ}=39.8$ ns. Symbols and numbers mark the largest squares with at least 80\% fidelity. (c) Time and loss per bond saved by $\pi$ flux relative to CZ in an infinite lattice, against the CZ layer duration $t_{\rm CZ}$. Numbers give the break-even values of $t_{\rm CZ}$, below which CZ is better. Dotted lines mark $t_{\rm CZ}=39.8$ ns, used in our CZ simulations, and 24 ns, a demonstrated CZ gate~\cite{chen}. (d) Infidelity at $g/2\pi=1.25$ MHz when the exchange tones on the two reversed bonds are shifted by $\pi+\Delta\varphi$ instead of $\pi$. Uniform signs have no reversed bonds and are unaffected. The dashed line is CZ, as in (a).}
\end{figure*}

\textit{How errors accumulate.}---We now compare lattices of different sizes and include relaxation and dephasing in the fidelity $F$. Fidelities of independent parts multiply, so we measure the loss per bond as
\begin{equation}
 \epsilon(M)=-\frac{\ln F}{M},\qquad F=e^{-M\epsilon(M)} .
 \label{eq:loss}
\end{equation}
For small errors $-\ln F_c\simeq1-F_c$, so Eq.~(\ref{eq:var}) gives the coherent part of $\epsilon$ as $(g/\alpha)^2V(s)/M$. Away from the lattice boundary, $\epsilon$ does not depend on lattice size, so $F$ falls exponentially with $M$ [Fig.~\ref{fig:results}(b) and Sec.~S6 of the Supplemental Material~\cite{supplement}].

The drive strength sets a trade-off. The coherent loss per bond found above grows as $g^2$, while a stronger drive shortens the pulse, $\pi/(4g)$, and so reduces relaxation and dephasing. In this model the bond signs affect only the coherent loss. During the ideal pulse the excited-state population of qubit $i$, $[1-\cos^{k_i}(2gt)]/2$, is independent of the signs (Sec.~S6 of the Supplemental Material~\cite{supplement}). The loss per bond therefore has three parts,
\begin{equation}
 \epsilon(g)\simeq Ag^2+B/g+C ,
 \label{eq:budget}
\end{equation}
with $A=7.19/\alpha^2$ for uniform signs and $2.07/\alpha^2$ for $\pi$ flux in the bulk. The term $B/g$ accounts for relaxation and dephasing during the entangling pulse, and $C$ for the same effects during the single-qubit rotations that turn the pulse output into the cluster state. Both are independent of the bond signs. To first order in $1/T_1$ and $1/T_\phi$, the Lindblad master equation gives, at each moment, the rate at which relaxation and dephasing lower the fidelity of the ideal, noiseless state. Integrating this rate over the pulse and dividing by $M$ gives $B/g$, and integrating it over the rotations gives $C$ (Sec.~S6 of the Supplemental Material~\cite{supplement}). In the bulk each qubit has four neighbors and there are two bonds per qubit, giving
\begin{equation}
 B=\frac{\pi}{8}\left(\frac{5}{16T_1}+\frac{93}{256T_\phi}\right),\qquad
 C=\frac{t_r}{4}\left(\frac{1}{T_1}+\frac{1}{T_\phi}\right),
 \label{eq:bc}
\end{equation}
where $t_r=26$ ns is the time spent on rotations and $T_\phi=[T_2^{-1}-(2T_1)^{-1}]^{-1}$ is the pure-dephasing time. For all three protocols we use $T_1=50\,\mu$s and take the Carr--Purcell--Meiboom--Gill coherence time of $62\,\mu$s~\cite{jiang} as the effective $T_2$, so that $T_\phi=163\,\mu$s. This Markovian model does not capture slow flux noise, which modulating a coupler away from its sweet spot can add. Minimizing $\epsilon(g)$ in Eq.~(\ref{eq:budget}) over $g$ gives
\begin{equation}
 g_*=\left(\frac{B}{2A}\right)^{1/3},\qquad
 \epsilon_*=3A^{1/3}\left(\frac{B}{2}\right)^{2/3}+C .
 \label{eq:power}
\end{equation}
In the bulk, the $\pi$-flux protocol reduces the total loss per bond by 27\% relative to the uniform-sign protocol. We optimize the drive strength separately for each protocol. With $\pi$ flux, coherent loss grows more slowly as we increase the drive, so we can drive the transmons harder. The shorter pulse leaves less time for relaxation and dephasing.

To compare the preparation time and fidelity of our protocol with the conventional method of creating cluster states on superconducting processors~\cite{cao,jiang}, we model the CZ protocol (top route in Fig.~\ref{fig:routes}) with the same $T_1$ and $T_2$ and compute its loss in the same way as $B$ and $C$. We include no coherent error in this protocol, which favors CZ. We set each layer to $t_{\rm CZ}=39.8$ ns, the gate duration with the lowest CZ error in our simulations (Sec.~S8 of the Supplemental Material~\cite{supplement}). The whole sequence then takes 175 ns, and in an infinite lattice its loss per bond is $\epsilon=1.0\times10^{-3}$ (Sec.~S7 of the Supplemental Material~\cite{supplement}). For a square cluster of any size, we compute the fidelity $F$ of both protocols from the losses of that cluster, including the fewer neighbors of the qubits at its edges (Secs.~S6 and S7 of the Supplemental Material~\cite{supplement}). For a target fidelity $F_{\min}$, the largest cluster is the largest square with $F\ge F_{\min}$ [Fig.~\ref{fig:results}(b)].

\textit{Comparison.}---Figures~\ref{fig:results}(a) and \ref{fig:results}(d) show simulations of nine transmons with control pulses smoothed as in Fig.~\ref{fig:count}(b). We keep three levels per transmon for uniform signs and $\pi$ flux and four for CZ, with 0.5 ns time steps (Sec.~S8 of the Supplemental Material~\cite{supplement}). We add relaxation and dephasing by integrating the same first-order loss rate that gives $B$ and $C$ along the simulated evolution. The CZ sequence starts with a 15.9 ns rotation followed by four layers of duration $t_{\rm CZ}$. Each CZ gate uses an exchange coupling $J$ between the two transmons, limited to $J/2\pi\le10$ MHz, about six times our optimal drive with $\pi$ flux (1.72 MHz) and nine times that with uniform signs (1.14 MHz). Shorter gates are less accurate: at 35.8 ns the coherent gate error alone is already 0.85\%.

Figure~\ref{fig:results}(a) compares the three protocols on the $3\times3$ grid. The CZ result does not depend on $g$ and appears as a dashed line: it takes 175 ns and has 2.11\% infidelity. In the two single-pulse protocols, uniform signs and $\pi$ flux, a stronger drive shortens the sequence, from 128 ns at $g/2\pi=1.25$ MHz to 78 ns at 2.5 MHz, which reduces relaxation and dephasing, but raises the coherent error as $g^2$. With uniform signs, the coherent error grows faster than relaxation and dephasing fall, so the infidelity rises from 1.24\% to 1.71\%. With $\pi$ flux, the coherent error is about three times smaller, so a stronger drive pays off: the infidelity is lowest, 0.94\%, at $g/2\pi=1.77$ MHz, where the sequence takes 99 ns. At every drive, both single-pulse protocols are faster than CZ and have lower infidelity. Equation~(\ref{eq:budget}), evaluated with $V(s)$, $B$ and $C$ of the $3\times3$ grid, reproduces all six single-pulse simulations within 3.1\%. Optimizing the detunings separately for uniform signs and for $\pi$ flux changes the bulk suppression from 71.2\% to 70.6\% and leaves the predicted size limits unchanged (Sec.~S9 of the Supplemental Material~\cite{supplement}).

Nine transmons are the most we can simulate, so for larger clusters we use Eq.~(\ref{eq:budget}) and the CZ model of Sec.~S7 of the Supplemental Material~\cite{supplement}. Figure~\ref{fig:results}(b) shows how the infidelity of a square cluster grows with its number of qubits, with each sign pattern at its optimal drive. At 80\% fidelity, the CZ protocol with $t_{\rm CZ}=39.8$ ns reaches a cluster of 100 qubits, the uniform-sign protocol 121 qubits, and the $\pi$-flux protocol 169 qubits. Giving every square $\pi$ flux without changing the drive already reaches 144.

The advantage of the $\pi$-flux protocol over the CZ protocol depends on the CZ layer duration $t_{\rm CZ}$. Figure~\ref{fig:results}(c) shows, for an infinite lattice, how much time and loss per bond the $\pi$-flux protocol at its optimal drive saves relative to the CZ protocol as a function of $t_{\rm CZ}$. The CZ sequence, a 15.9 ns rotation of every qubit to $\ket{+}$ followed by four layers, takes $15.9\text{ ns}+4t_{\rm CZ}$. At $t_{\rm CZ}=39.8$ ns, the $\pi$-flux protocol takes 44\% less time than the CZ protocol, 99 ns instead of 175 ns, and loses 38\% less per bond, $6.3\times10^{-4}$ instead of $1.0\times10^{-3}$. The $\pi$-flux protocol is faster for $t_{\rm CZ}>20.7$ ns and loses less per bond for $t_{\rm CZ}>24.5$ ns. With $t_{\rm CZ}=24$ ns, the duration of a demonstrated CZ gate~\cite{chen}, the CZ protocol reaches a cluster of 169 qubits at 80\% fidelity, the same as the $\pi$-flux protocol. With 28 ns, which includes the padding reported for that gate, it reaches 144 qubits. These CZ results include only relaxation and dephasing at our coherence times. In practice, every bond needs one CZ gate, and the measured error of that gate alone, 0.07\% at best~\cite{chen}, is larger than the total loss per bond of the $\pi$-flux protocol, 0.063\%.

\textit{Robustness.}---The $\pi$-flux protocol needs the $\pi$ phase shift on its reversed bonds to be accurate. In Eq.~(\ref{eq:lab}), $(a_i+a_i^\dagger)(a_j+a_j^\dagger)$ contains the exchange terms $a_i^\dagger a_j+a_ia_j^\dagger$ and the squeezing terms $a_i^\dagger a_j^\dagger+a_ia_j$, both with sign $s_{ij}$. Suppose the exchange tone on each reversed bond is shifted by $\pi+\Delta\varphi$ instead of $\pi$, which replaces $a_i^\dagger a_j$ by $e^{\ii\Delta\varphi}a_i^\dagger a_j$, while the squeezing tone is shifted by exactly $\pi$. Exchange and squeezing then no longer cancel $YY$ exactly, so the bond no longer carries the pure $XX$ interaction of Eq.~(\ref{eq:h2}) and gains a term proportional to $g\sin\Delta\varphi\,(X_iY_j-Y_iX_j)$, which does not commute with the $XX$ terms of neighboring bonds. The infidelity therefore grows as $\sin^2\Delta\varphi$. Figure~\ref{fig:results}(d) shows this on the $3\times3$ grid at $g/2\pi=1.25$ MHz, where $\pi$ flux reverses two bonds. The infidelity rises from 1.05\% at $\Delta\varphi=0$ and reaches the uniform-sign value of 1.24\% at $4.85^\circ$, so the reversed exchange tones must be set to within a few degrees of $\pi$. Uniform signs reverse no bonds and are unaffected.

Section~S9 of the Supplemental Material~\cite{supplement} also tests random static errors in the amplitudes and phases of both tones, the detunings, residual couplings, anharmonicities and decoherence rates. In all 64 samples on the $3\times3$ grid, $\pi$ flux kept a lower infidelity than uniform signs without recalibration, with medians of 1.12\% and 1.31\%, and the advantage persisted when the errors were correlated or doubled.

Pumping the coupler can also leave a residual coupling between neighbors, a static cross-Kerr term $\zeta\,n_in_j$ on each bond, added to Eq.~(\ref{eq:lab}). It shifts the frequency of qubit $i$ by $\zeta$ whenever its neighbor $j$ is excited. Such couplings can be large: a SQUID coupler producing 1.13 MHz of squeezing showed a bias-dependent cross-Kerr coupling of $-9.16$ MHz~\cite{koenig}. With $\zeta/2\pi=100$ kHz, of the same sign as $\alpha$, and the detunings optimized for each sign pattern, $\pi$ flux still removes 63\% of the coherent loss of uniform signs in the bulk, but the $13\times13$ cluster reaches only 79.8\% fidelity, just below the 80\% used for the size limits (Sec.~S9 of the Supplemental Material~\cite{supplement}). Pumping can also add dephasing. The advantage of the $\pi$-flux protocol over the CZ protocol at $t_{\rm CZ}=39.8$ ns disappears if this adds $3.8\times10^{-4}$ to the loss per bond in the bulk.

\textit{Experimental feasibility.}---Liang \textit{et al.} realized the Ising interaction $XX$ on a chain of six transmons~\cite{liang}. They modulated the tunable coupler of each bond at the difference and at the sum of the two qubit frequencies, which produced exchange and two-mode squeezing of equal strength, $g/2\pi=0.75$ MHz. To calibrate the relative drive phases, they initialized three neighboring qubits in $\ket{000}$ and measured the population of $\ket{101}$ as they varied the phase of one squeezing tone. At a synthetic flux of $\pi$, destructive interference suppressed this population. Our protocol requires shifting the phases of both tones by $\pi$ on selected bonds of a square lattice. At the demonstrated 0.75 MHz, Eq.~(\ref{eq:budget}) predicts that $\pi$ flux lowers the loss per bond by only 7\%; the full 27\% needs 1.72 MHz, more than twice that.

In summary, we proposed preparing a two-dimensional cluster state on a transmon lattice with a single parametric pulse that drives exchange and two-mode squeezing of equal strength on every bond. Together they give an Ising $XX$ interaction, which entangles all neighboring qubits at once, instead of four layers of CZ gates. With every bond driven in phase, virtual transitions to the second excited state leave a coherent error that accumulates as the lattice grows. Reversing the drive phases on selected bonds puts $\pi$ flux through every square, which cancels most of this leading coherent error without adding time or gates. Each bond then loses less, so a larger cluster reaches the same fidelity: at 80\% fidelity, Eq.~(\ref{eq:budget}) predicts 169 qubits with $\pi$ flux, against 121 with uniform signs and 100 with the CZ protocol.

The mechanism is not specific to the square cluster. Whenever simultaneous interactions share qubits, virtual transitions to a higher level interfere around closed loops. If the target is a Clifford layer, as for any graph state, the bond signs are free, because changing one costs only a Pauli frame. The same choice therefore applies to any graph with square loops, including three-dimensional cubic clusters, where each bond borders twice as many squares. Lattices without squares, such as heavy-hex lattices, gain nothing at this order.

\textit{Data availability.}---The accompanying source package includes the pulse arrays, numerical data, figure scripts and independent checks of the flux law [Eq.~(\ref{eq:flux})] and the square weights [Eq.~(S12) of the Supplemental Material~\cite{supplement}]. It includes results of the nine-site detuning optimizations and the CZ duration scan. The optimization routines for those controls are outside the package.

\textit{AI Use Disclosure.}---The author used OpenAI Codex (GPT-6.3 Astra) to assist with protocol design and analytical derivations, and Codex and Anthropic Claude (Opus 5.5) to assist with simulation code, numerical checks, figures and manuscript preparation. In a review of the manuscript, one of these tools proposed the closed form of the square weights [Eq.~(S12)]. The author directed the work, checked the derivations and numerical results, including the closed form against exact calculations, and takes responsibility for the manuscript.

\renewcommand{\bibfont}{\small\raggedright}
\bibliography{references}
\end{document}


\begin{center}
{\small\bfseries\color{teal} SUPPLEMENTAL MATERIAL}\\[6pt]
{\Large\bfseries Suppressing Coherent Errors in Transmon\\[3pt]
Cluster-State Preparation with Synthetic Gauge Flux}\\[7pt]
Sina Soleimanikahnoj
\end{center}
Sections~\ref{sec:levels}--\ref{sec:variance} derive the effective Hamiltonian, show that the ideal pulse prepares the cluster state up to local rotations, and express the leading fidelity loss as a variance. Section~\ref{sec:signs} evaluates this variance, first on four qubits and then on any open grid. It derives the flux law, the weight of each square and the sign-independent part $V_0$ [Eqs.~\eqref{eq:flux-law}, \eqref{eq:weight} and \eqref{eq:vzero-finite}] and gives the bulk and nine-qubit values. Section~\ref{sec:shape} investigates realistic pulse shapes and shows that the flux law, and with it the advantage of $\pi$ flux, persists. Sections~\ref{sec:noise} and \ref{sec:cz} derive the decoherence models of our protocol, with uniform signs and with $\pi$ flux, and of the CZ protocol used as a reference. Section~\ref{sec:checks} describes the nine-qubit simulations and compares them with Eq.~(8), Sec.~\ref{sec:robust} tests robustness to errors in the controls and the device, and Sec.~\ref{sec:shots} lists the five nine-qubit settings of Fig.~2(b). Unprefixed equation and figure numbers refer to the Letter.

\sect{sec:levels}{From the Hamiltonian to the effective Hamiltonian}
The lattice is a graph with $N$ sites $i$, one transmon each, and a set $E$ of $M$ bonds $(ij)$. Site $i$ has $k_i$ neighbors, which form the set $\mathcal N(i)$, and $n_i=a_i^\dagger a_i$ counts the excitations of transmon $i$. In the frame rotating with each transmon ($\hbar=1$), Eq.~(1) of the Letter reads
\[
 H =
 \underbrace{\frac{\alpha}{2}\sum_i n_i(n_i-1)}_{H_0}
 +\underbrace{\sum_i\delta_i n_i}_{D}
 +\underbrace{g\sum_{(ij)\in E}s_{ij}
 (a_i+a_i^\dagger)(a_j+a_j^\dagger)}_{W}.
\]
In the occupation basis $H_0+D$ is diagonal. The detunings vanish at $g=0$, so the unperturbed Hamiltonian is $H_0$. It assigns zero energy to $\ket{0}$ and $\ket{1}$ and the signed anharmonicity $\alpha$ to $\ket{2}$.

\subt{Perturbation theory.}
Let $P$ project onto the qubit subspace. All its states have zero unperturbed energy, so we use degenerate perturbation theory, a Schrieffer--Wolff transformation~\cite{lowdin,bravyi}, in $g/|\alpha|\ll1$. The perturbation is $W+D$. The drive $W$ is first order in $g$. We choose the detunings to cancel frequency shifts of order $g^2/|\alpha|$, so $D$ enters at second order.

The drive combines exchange and two-mode squeezing~\cite{liang} with equal signed strength $s_{ij}g$ on each bond ($s_{ij}=\pm1$). We denote the choice of signs by $s=(s_{ij})_{(ij)\in E}$. Within $P$ we have $PWP=gK_s$, where $K_s=\sum_{(ij)\in E}s_{ij}X_iX_j$. For both interactions we assume the harmonic-oscillator matrix element $\bra{2}a^\dagger\ket{1}=\sqrt2$. Second-order perturbation theory in $W$, summing all virtual transitions through states with one or two sites in $\ket{2}$, gives
\begin{equation}
 H_{\rm eff}=gK_s+\sum_i\delta_in_i-\frac{2g^2}{\alpha}\Big[\sum_ik_in_i+\sum_{(ij)\in E}n_in_j
 +2\sum_in_i\!\!\sum_{j<l\in\mathcal N(i)}\!\!s_{ij}s_{il}X_jX_l\Big],
 \label{eq:heff}
\end{equation}
where $n_i=(1-Z_i)/2$ within $P$. The last term couples two neighbors $j$ and $l$ of an excited qubit $i$: the drive on bond $ij$ lifts $i$ to $\ket{2}$ and the drive on bond $il$ brings it back.

\subt{Choice of detuning.}
The first two terms in the bracket of Eq.~\eqref{eq:heff} shift the frequency of each qubit. Exciting qubit $i$ changes them by $k_i+\sum_{j\in\mathcal N(i)}n_j$, which depends on how many of its neighbors are excited. Averaged over the $2^{k_i}$ states of its neighbors, each neighbor is excited half the time, so this change is $k_i+k_i/2=3k_i/2$ on average, and the average frequency shift of qubit $i$ is $-(2g^2/\alpha)(3k_i/2)=-3k_ig^2/\alpha$. We set $\delta_i=3k_ig^2/\alpha$ to cancel it. In Eq.~\eqref{eq:heff} the single-qubit terms then combine as $\delta_in_i-(2g^2/\alpha)k_in_i=(g^2/\alpha)k_in_i$, and the effective Hamiltonian becomes
\begin{equation}
\begin{aligned}
 H_{\rm eff}={}&gK_s+\frac{g^2}{\alpha}\,h_s,\\
 h_s={}&\sum_i k_i n_i-2\sum_{(ij)\in E}n_i n_j
 -4\sum_i n_i\!\!\sum_{\substack{j,l\in\mathcal N(i)\\j<l}}\!\!s_{ij}s_{il}X_jX_l ,
\end{aligned}
 \tag{S1a}\label{eq:hs}
\end{equation}
which is Eq.~(2) of the Letter. The dimensionless operator $h_s$ contains all the unwanted interactions from virtual transitions to $\ket{2}$. Its first two terms do not depend on the bond signs and combine to $\sum_{(ij)\in E}(1-Z_iZ_j)/2$, a $ZZ$ coupling on each bond whose average frequency shift is zero. Only the last term depends on the bond signs $s$.

\subt{Interference on a square.}
In Fig.~2(a), qubits $j$ and $l$ couple through either $i$ or $k$. The two routes contribute the following term to $H_{\rm eff}$,
\[
 -\frac{4g^2}{\alpha}
 \left(n_i s_{ij}s_{il}+n_k s_{kj}s_{kl}\right)X_jX_l .
\]
For positive bonds the two terms add as $n_i+n_k$. Reversing bond $jk$ creates $\pi$ flux and changes the sum to $n_i-n_k$ [Eq.~(3)]. The contributions cancel exactly when both $i$ and $k$ are excited. If only one is excited, only one route contributes. Simulations of the full three-level Hamiltonian confirm the resulting steps in Fig.~2(b) within 2.3\%.

Conjugating $K_s$ and $h_s$ by $Z_i$ reverses all signs at $i$. Since $Z_i$ leaves the vacuum invariant, the fidelity is unchanged by this reversal. A product of signs around a loop is unchanged too, because two of its bonds meet at $i$.

\sect{sec:frame}{Generation of the cluster state up to local rotations}
The target is the cluster state $\ket{G}=\prod_{(ij)\in E}\cz_{ij}\ket{+}^{\otimes N}$. Since all terms of the ideal interaction $gK_s$ commute, a pulse of duration $\tau=\pi/(4g)$ gives
\begin{equation}
 \ket{\psi_s}=e^{-\ii gK_s\tau}\ket{0}^{\otimes N}
 =\prod_{(ij)\in E}e^{-\ii s_{ij}\pi X_iX_j/4}\,\ket{0}^{\otimes N}.
 \label{eq:signs}
\end{equation}
A Hadamard $H$ on every qubit turns each $X$ into $Z$ and $\ket0$ into $\ket+$, so that
\[
 H^{\otimes N}\ket{\psi_s}=\prod_{(ij)\in E}e^{-\ii s_{ij}\pi Z_iZ_j/4}\,\ket{+}^{\otimes N}.
\]
On any bond, a CZ gate equals this $ZZ$ phase followed by a $Z$ rotation on each of its two qubits, up to a global phase,
\[
 \cz_{ij}\propto e^{\ii s_{ij}\pi Z_i/4}\,e^{\ii s_{ij}\pi Z_j/4}\,e^{-\ii s_{ij}\pi Z_iZ_j/4},
\]
for either sign $s_{ij}=\pm1$. The pulse already provides the $ZZ$ phases, so only the $Z$ rotations must be added. Collecting them at each qubit and applying them after the Hadamard gives one local operation per qubit,
\begin{equation}
 V_i=\exp\!\Big(\frac{\ii\pi}{4}Z_i\sum_{j\in\mathcal N(i)}s_{ij}\Big)H_i ,
 \label{eq:localrotations}
\end{equation}
and for any choice of bond signs
\begin{equation}
 \Big(\bigotimes_i V_i\Big)\ket{\psi_s}\propto\ket{G}.
 \label{eq:target}
\end{equation}

\sect{sec:variance}{Fidelity loss due to unwanted interactions}
\subt{Which states do we compare?}
To determine how the unwanted virtual transitions to $\ket{2}$, described by $h_s$ in Eq.~\eqref{eq:hs}, affect the final cluster state, we compare the ideal pulse output $\ket{\psi_s}$ in Eq.~\eqref{eq:signs} with the output of the full effective Hamiltonian of Eq.~\eqref{eq:hs}, $\ket{\widetilde\psi_s}=e^{-\ii H_{\rm eff}\tau}\ket{0}^{\otimes N}$. The local rotations in Eq.~\eqref{eq:localrotations} map $\ket{\psi_s}$ to $\ket{G}$ up to a phase. Since they preserve inner products, we can evaluate the coherent fidelity of the cluster state before applying them,
\[
 F_c=\left|\bra{G}\left(\bigotimes_i V_i\right)\ket{\widetilde\psi_s}\right|^2
     =\big|\langle\psi_s\mid\widetilde\psi_s\rangle\big|^2 .
\]
The calculation below treats only coherent errors within the qubit subspace. The simulations of Sec.~\ref{sec:checks} also track the leakage, the population left outside the qubit levels at the end of the pulse.

\subt{How does the error accumulate?}
In the interaction picture of $gK_s$, the ideal state stays at the vacuum $\ket{\Omega}=\ket{0}^{\otimes N}$. The unwanted interaction becomes $(g^2/\alpha)e^{\ii gtK_s}h_s e^{-\ii gtK_s}$. Integrating it over the pulse gives the first-order correction. With $u=gt$ and $\lambda=g/\alpha$ we obtain
\[
 \ket{\psi_I}=e^{\ii g\tau K_s}\ket{\widetilde\psi_s}
 =\ket{\Omega}-\ii\lambda\bar h_s\ket{\Omega}+O(\lambda^2),
 \qquad
 \bar h_s=\int_0^{\pi/4}e^{\ii uK_s}h_s e^{-\ii uK_s}\,du .
\]

\subt{Which part lowers the fidelity?}
A global phase of $\ket{\psi_I}$ leaves $F_c=|\langle\Omega\mid\psi_I\rangle|^2$ unchanged. The part of the correction $-\ii\lambda\bar h_s\ket{\Omega}$ along the vacuum only adds such a phase, and only the part perpendicular to it lowers the fidelity. To separate them, we write $\avg{\cdot}_0$ for an expectation value in the vacuum $\ket{\Omega}$ and split the state into two components,
\[
 \ket{\psi_I}=
 \underbrace{\big(1-\ii\lambda\avg{\bar h_s}_0\big)\ket{\Omega}}_{\text{parallel to the vacuum}}
 -\underbrace{\ii\lambda\big(\bar h_s-\avg{\bar h_s}_0\big)\ket{\Omega}}_{\text{perpendicular to the vacuum}}
 +O(\lambda^2).
\]
The first term is the vacuum times $e^{-\ii\lambda\avg{\bar h_s}_0}$ to first order, a pure phase because $\bar h_s$ is Hermitian, so it does not lower the fidelity. Since the state is normalized, $1-F_c$ is the squared norm of the second, perpendicular term, $\lambda^2\|(\bar h_s-\avg{\bar h_s}_0)\ket{\Omega}\|^2$, which is $\lambda^2$ times the variance of $\bar h_s$ in the vacuum,
\begin{equation}
 \boxed{1-F_c=\left(\frac{g}{\alpha}\right)^2
 \underbrace{\left(\avg{\bar h_s^2}_0-\avg{\bar h_s}_0^2\right)}_{V(s)}
 +O(\lambda^3).}
 \label{eq:variance}
\end{equation}

\sect{sec:signs}{The coherent loss on an open grid}
\begingroup
\setlength{\abovedisplayskip}{4pt}
\setlength{\belowdisplayskip}{4pt}
\setlength{\belowdisplayshortskip}{3pt}
\setlength{\parskip}{4pt}
In Sec.~\ref{sec:levels} the two routes across a square canceled at $\pi$ flux when both intermediate qubits were excited. Their occupations change during the pulse, so it is not obvious how much of this cancellation survives in the loss $V(s)$ of Eq.~\eqref{eq:variance}. This section computes $V(s)$, first on one square and then on any open grid.

\subsec{sec:states}{The loss as a sum over excited states}
In $\ket{\mathbf{x}}=\ket{x_0\cdots x_{N-1}}$, $x_i=1$ if qubit $i$ is excited and $0$ otherwise. With $\ket{\Omega}=\ket{\mathbf{0}}$, inserting $\sum_{\mathbf{x}}\ket{\mathbf{x}}\bra{\mathbf{x}}=\id$ between the two factors of $\bar h_s$ in Eq.~\eqref{eq:variance} gives
\begin{equation}
 V(s)=
 \underbrace{\sum_{\mathbf{x}}|\bra{\mathbf{x}}\bar h_s\ket{\Omega}|^2}_{\avg{\bar h_s^2}_0}
 -\underbrace{|\bra{\Omega}\bar h_s\ket{\Omega}|^2}_{\avg{\bar h_s}_0^2}
 =\sum_{\mathbf{x}\ne\mathbf{0}}|\bra{\mathbf{x}}\bar h_s\ket{\Omega}|^2 .
 \label{eq:flips}
\end{equation}
The vacuum term cancels. We add all amplitudes leading to the same $\ket{\mathbf{x}}$ before squaring.

Starting from the vacuum, $h_s$ alone does nothing: every term in Eq.~\eqref{eq:hs} contains an occupation operator, so $h_s\ket{\Omega}=0$. The ideal pulse, however, excites pairs of qubits. A qubit excited during the pulse can be promoted to $\ket{2}$ by its interaction with one neighbor and brought back to $\ket{1}$ by its interaction with another. This process effectively couples the two neighbors.

\subsec{sec:square}{One square: two routes that cancel at \texorpdfstring{$\pi$}{π} flux}
Number the corners of an isolated square $p$ clockwise from 0 to 3 and let $\Phi_p=s_{01}s_{12}s_{23}s_{30}$. Each term in $K_s$ and $h_s$ flips zero or two qubits, so starting from the vacuum, $\bar h_s\ket{\Omega}$ reaches only states with an even number of excitations. Excluding the vacuum, the sum in Eq.~\eqref{eq:flips} therefore has seven terms: the six states with two excitations and the one with four.

For each of the 16 choices of bond signs, we evaluated $\bra{\mathbf{x}}\bar h_s\ket{0000}$ directly for all seven states by expanding $e^{\pm\ii uK_s}$ in the computational basis and integrating term by term from $u=0$ to $u=\pi/4$. The last column gives the contribution \emph{per state}.

\begin{center}
\renewcommand{\arraystretch}{1.6}
\begin{tabular}{@{}llcc@{}}
\toprule
Excited qubits & States $\ket{\mathbf{x}}$ & Count & $|\bra{\mathbf{x}}\bar h_s\ket{0000}|^2$\\
\midrule
\addlinespace[3pt]
Two neighbors & $\ket{1100},\ \ket{0110},\ \ket{0011},\ \ket{1001}$ & 4 & $\dfrac{9}{16}$ \\[9pt]
Two opposite corners & $\ket{0101},\ \ket{1010}$ & 2 & $\dfrac{\pi^2}{8}(1+\Phi_p)$ \\[9pt]
All four corners & $\ket{1111}$ & 1 & $\dfrac{\pi^2}{32}(1+\Phi_p)$ \\[6pt]
\bottomrule
\end{tabular}
\end{center}

Summing the seven squared magnitudes gives
\begin{equation}
 V(s)=4\cdot\frac{9}{16}
 +2\cdot\frac{\pi^2}{8}(1+\Phi_p)
 +\frac{\pi^2}{32}(1+\Phi_p)
 =\boxed{\frac94+\frac{9\pi^2}{32}(1+\Phi_p)} .
 \label{eq:square-classes}
\end{equation}
At zero flux ($\Phi_p=+1$), $V\simeq7.802$. At $\pi$ flux ($\Phi_p=-1$), only the four neighboring pairs contribute and $V=2.25$.

So $V$ splits into a sign-independent part $V_0=9/4+9\pi^2/32$ and a part $w_p\Phi_p$ with weight $w_p=9\pi^2/32$. The two states with opposite corners excited, $\ket{0101}$ and $\ket{1010}$, supply $2\cdot\pi^2/8$, or $8/9$ of this weight, and the state with all four corners excited supplies the rest. For the first of them,
\[
 \bra{0101}\bar h_s\ket{0000}
 =-\frac{\pi}{4}\bigl(\underbrace{s_{01}s_{03}}_{\text{via }0}
 +\underbrace{s_{12}s_{23}}_{\text{via }2}\bigr)
 =-\frac{\pi}{4}s_{01}s_{03}(1+\Phi_p).
\]
The two contributions cancel exactly at $\pi$ flux even though the occupations of qubits 0 and 2 change during the pulse.
Squaring this amplitude shows how one state adds to each part,
\begin{equation}
 \left|\bra{0101}\bar h_s\ket{0000}\right|^2
 =\underbrace{\frac{\pi^2}{8}}_{\text{adds to }V_0}
 +\underbrace{\frac{\pi^2}{8}}_{\text{adds to }w_p}\Phi_p .
 \label{eq:state-weight}
\end{equation}

\subsec{sec:law}{Any grid: one term per square}
On a larger grid we expand $V(s)$ of Eq.~\eqref{eq:flips} exactly in products of bond signs, in integer arithmetic (\emph{exact\_weights.py}). On all 78 rectangles up to $13\times13$, only a constant and one term per elementary square, proportional to its flux, survive. This is the flux law,
\begin{equation}
 \boxed{V(s)=V_0+\sum_p w_p\Phi_p,}
 \label{eq:flux-law}
\end{equation}
where $V_0$ does not depend on the bond signs and the weight $w_p$ of square $p$ is the coefficient of $\Phi_p$. Since $X_jX_l$ commutes with $K_s$, only the occupation operators in Eq.~\eqref{eq:hs} evolve during the pulse. The bond terms in $K_s$ commute with one another, so only bonds incident on qubit $i$ enter the evolution of $n_i$. Each amplitude $\bra{\mathbf{x}}\bar h_s\ket{\Omega}$ is therefore a sum of local products of bond signs, and squaring it multiplies these products in pairs. An exhaustive enumeration of the local products that reach the same state (\emph{local\_products.py}), which does not depend on the grid size, finds that the product of any two of them is the flux of a single square. The rest of this section computes the two coefficients, $w_p$ in Sec.~\ref{sec:weights} and $V_0$ in Sec.~\ref{sec:bulk}.

\subsec{sec:weights}{The weight of a square depends on its position}
\begin{minipage}[c]{.305\linewidth}
\centering
\begin{tikzpicture}[x=25pt,y=-25pt]
\foreach \x in {0,...,4}{\foreach \y in {0,...,4}{
\pgfmathtruncatemacro{\cx}{min(\x,4-\x)}
\pgfmathtruncatemacro{\cy}{min(\y,4-\y)}
\pgfmathtruncatemacro{\idx}{max(\cx,\cy)+3*min(\cx,\cy)}
\ifcase\idx\def\letter{A}\def\shade{teal!15}\or
\def\letter{B}\def\shade{teal!7}\or
\def\letter{C}\def\shade{teal!3}\or
\or\def\letter{D}\def\shade{ink!5}\or
\def\letter{E}\def\shade{ink!9}\or
\or\or\def\letter{F}\def\shade{ink!15}\fi
\fill[\shade] (\x,\y) rectangle ++(1,1);
\node[font=\small\bfseries,text=ink] at (\x+.5,\y+.5) {\letter};}}
\foreach \i in {0,...,5}{
\draw[wire,line width=.6pt] (\i,0)--(\i,5) (0,\i)--(5,\i);}
\foreach \x in {0,...,5}{\foreach \y in {0,...,5}{\fill[ink] (\x,\y) circle (1.4pt);}}
\end{tikzpicture}
\end{minipage}\hfill
\begin{minipage}[c]{.67\linewidth}\setlength{\parskip}{4pt}
In this $6\times6$ grid, squares with the same letter have the same weight $w_p$.

The degree $k_i$ of qubit $i$ is its number of neighbors: two at a corner of the grid, three on an edge and four inside. The outside neighbors of a corner of $p$ are its neighbors that are not on $p$. The weight depends only on the degrees of the four corners of $p$ and of their outside neighbors. These degrees are smaller only near the boundary, so in each direction it matters only whether a square touches the boundary, lies one square from it, or lies farther in. For example, a corner of B is next to the corner qubit of the grid, which has two neighbors. The corresponding qubit for C has three. So on any open $L\times L$ grid, with $L\geq5$ qubits on each side, every square belongs to one of the six classes shown on this $6\times6$ grid.

Each edge of an open $L\times L$ grid has $L-1$ squares: two A, two B and $L-5$ C. The next row in gives E in the same way, and F fills the remaining $(L-5)\times(L-5)$ block.
\end{minipage}

\subt{What enters $w_p$?}
For each of A--F, we collect the coefficient of $\Phi_p$ for every state in Eq.~\eqref{eq:flips}, as in Eq.~\eqref{eq:state-weight}.
\subt{Notation.}
The table uses
\begin{equation}
 H_d(m)=\frac12\int_0^{\pi/4}\sin^d(2u)\cos^{m-d}(2u)\,du ,
 \label{eq:H}
\end{equation}
which comes from the bond terms of $h_s$, and
\[
 C_k=\int_0^{\pi/4}\Big[2(c^k-1)-4(k-2)\,r^2c^{k-2}+2\tbinom{k-2}{2}r^4c^{k-4}\Big]\,du ,
\]
which comes from the site term at a corner of degree $k$. The last term is nonzero only for $k=4$, and $(C_2,C_3,C_4)=(-\pi/4,-\pi/2,-3\pi/8)$. For corner $i$ of $p$ the table also uses
\begin{equation}
 \Lambda_i=C_{k_i}+\sum_{j\in\mathcal N(i)\setminus p}H_2(k_i+k_j-2),
 \label{eq:L}
\end{equation}
where the sum runs over the outside neighbors of $i$. Number the corners of $p$ clockwise from 0 to 3 and write $m_i=k_i+k_{i+1}-2$ for side $(i,i+1)$, with indices modulo four. The table lists $(m_0,m_1,m_2,m_3)$ for each class. In the table $\Lambda(a)=C_3+H_2(a+1)$ and $\Lambda(a,b)=C_4+H_2(a+2)+H_2(b+2)$ denote $\Lambda_i$ for a corner with outside neighbors of degree $a$, or $a$ and $b$. With none, $\Lambda_i=C_2$. The last four columns are labeled by the qubits excited in $\ket{\mathbf x}$, and adding them gives $w_p$ for that class.
\par\smallskip
{\centering\footnotesize
\setlength{\tabcolsep}{1.5pt}
\renewcommand{\arraystretch}{1.0}
\begin{tabular*}{\linewidth}{@{\extracolsep{\fill}}ccccccc@{}}
\toprule
 & & & \multicolumn{4}{c}{Excited qubits in $\ket{\mathbf x}$}\\
\cmidrule(l){4-7}
Class & \shortstack{Squares\\in grid} & $(m_0,m_1,m_2,m_3)$ & \shortstack{Two opposite\\corners} & \shortstack{All four\\corners} & \shortstack{Three corners\\and one outside\\neighbor} & \shortstack{Four corners\\and two outside\\neighbors}\\
\midrule
\rowid{A} & $4$ & $(3,5,5,3)$ & $\twolines{2[C_2\Lambda(4,4)}{{}+\Lambda(3)\Lambda(3)]}$ & $\begin{gathered}2[H_2(m_0)+H_2(m_2)]\\[-2pt]{}\times[H_2(m_1)+H_2(m_3)]\end{gathered}$ & $\begin{gathered}2[H_3(m_0)H_3(m_1)\\[-2pt]{}+2H_3(m_1)H_3(m_2)\\[-2pt]{}+H_3(m_2)H_3(m_3)]\end{gathered}$ & $2H_4(m_1)H_4(m_2)$\\\rowdivider
\rowid{B} & $8$ & $(4,5,6,5)$ & $\twolines{2[\Lambda(2)\Lambda(4,4)}{{}+\Lambda(3)\Lambda(3,4)]}$ & $\begin{gathered}2[H_2(m_0)+H_2(m_2)]\\[-2pt]{}\times[H_2(m_1)+H_2(m_3)]\end{gathered}$ & $\begin{gathered}2[H_3(m_3)H_3(m_0)\\[-2pt]{}+H_3(m_0)H_3(m_1)\\[-2pt]{}+2H_3(m_1)H_3(m_2)\\[-2pt]{}+2H_3(m_2)H_3(m_3)]\end{gathered}$ & $\begin{gathered}2[H_4(m_1)H_4(m_2)\\[-2pt]{}+H_4(m_2)H_4(m_3)]\end{gathered}$\\\rowdivider
\rowid{C} & $4(L-5)$ & $(4,5,6,5)$ & $\twolines{2[\Lambda(3)\Lambda(4,4)}{{}+\Lambda(3)\Lambda(4,4)]}$ & $\begin{gathered}2[H_2(m_0)+H_2(m_2)]\\[-2pt]{}\times[H_2(m_1)+H_2(m_3)]\end{gathered}$ & $\begin{gathered}2[H_3(m_3)H_3(m_0)\\[-2pt]{}+H_3(m_0)H_3(m_1)\\[-2pt]{}+2H_3(m_1)H_3(m_2)\\[-2pt]{}+2H_3(m_2)H_3(m_3)]\end{gathered}$ & $\begin{gathered}2[H_4(m_1)H_4(m_2)\\[-2pt]{}+H_4(m_2)H_4(m_3)]\end{gathered}$\\\rowdivider
\rowid{D} & $4$ & $(6,6,6,6)$ & $\twolines{2[\Lambda(3,3)\Lambda(4,4)}{{}+\Lambda(3,4)\Lambda(3,4)]}$ & $\begin{gathered}2[H_2(m_0)+H_2(m_2)]\\[-2pt]{}\times[H_2(m_1)+H_2(m_3)]\end{gathered}$ & $\begin{gathered}4[H_3(m_3)H_3(m_0)\\[-2pt]{}+H_3(m_0)H_3(m_1)\\[-2pt]{}+H_3(m_1)H_3(m_2)\\[-2pt]{}+H_3(m_2)H_3(m_3)]\end{gathered}$ & $\begin{gathered}2[H_4(m_3)H_4(m_0)\\[-2pt]{}+H_4(m_0)H_4(m_1)\\[-2pt]{}+H_4(m_1)H_4(m_2)\\[-2pt]{}+H_4(m_2)H_4(m_3)]\end{gathered}$\\\rowdivider
\rowid{E} & $4(L-5)$ & $(6,6,6,6)$ & $\twolines{2[\Lambda(3,4)\Lambda(4,4)}{{}+\Lambda(3,4)\Lambda(4,4)]}$ & $\begin{gathered}2[H_2(m_0)+H_2(m_2)]\\[-2pt]{}\times[H_2(m_1)+H_2(m_3)]\end{gathered}$ & $\begin{gathered}4[H_3(m_3)H_3(m_0)\\[-2pt]{}+H_3(m_0)H_3(m_1)\\[-2pt]{}+H_3(m_1)H_3(m_2)\\[-2pt]{}+H_3(m_2)H_3(m_3)]\end{gathered}$ & $\begin{gathered}2[H_4(m_3)H_4(m_0)\\[-2pt]{}+H_4(m_0)H_4(m_1)\\[-2pt]{}+H_4(m_1)H_4(m_2)\\[-2pt]{}+H_4(m_2)H_4(m_3)]\end{gathered}$\\\rowdivider
\rowid{F} & $(L-5)^2$ & $(6,6,6,6)$ & $\twolines{2[\Lambda(4,4)\Lambda(4,4)}{{}+\Lambda(4,4)\Lambda(4,4)]}$ & $\begin{gathered}2[H_2(m_0)+H_2(m_2)]\\[-2pt]{}\times[H_2(m_1)+H_2(m_3)]\end{gathered}$ & $\begin{gathered}4[H_3(m_3)H_3(m_0)\\[-2pt]{}+H_3(m_0)H_3(m_1)\\[-2pt]{}+H_3(m_1)H_3(m_2)\\[-2pt]{}+H_3(m_2)H_3(m_3)]\end{gathered}$ & $\begin{gathered}2[H_4(m_3)H_4(m_0)\\[-2pt]{}+H_4(m_0)H_4(m_1)\\[-2pt]{}+H_4(m_1)H_4(m_2)\\[-2pt]{}+H_4(m_2)H_4(m_3)]\end{gathered}$\\
\bottomrule
\end{tabular*}\par}
\smallskip

\subt{The weight of any square.}
Adding up each row gives the weight of that class. Expressing the entries in terms of the corner degrees $k_i$ and the coefficients $\Lambda_i$, which account for the degrees of the outside neighbors, we obtain the weight of any square,
\begin{equation}
 \boxed{\begin{aligned}
 w_p={}&2(\Lambda_0\Lambda_2+\Lambda_1\Lambda_3)+2[H_2(m_0)+H_2(m_2)][H_2(m_1)+H_2(m_3)]\\
 &+2\sum_{i=0}^3\sum_{\nu=1}^{k_i-2}\binom{k_i-2}{\nu}
 H_{2+\nu}(m_{i-1})H_{2+\nu}(m_i).
 \end{aligned}}
 \label{eq:weight}
\end{equation}
Equation~\eqref{eq:weight} agrees with the exact weights of all 3367 squares on those 78 rectangles, and of 780 more on 100 grids with randomly deleted bonds, within $4\times10^{-15}$ (\emph{analytic\_weights.py}).

\subt{Uniform flux.}
With the same flux $\Phi$ on every square, Eq.~\eqref{eq:flux-law} reduces to a sum over the six classes,
\begin{equation}
 V=V_0+\Phi\bigl[4w_A+8w_B+4(L-5)w_C+4w_D+4(L-5)w_E+(L-5)^2w_F\bigr].
 \label{eq:class-sum}
\end{equation}
Since $\Lambda_i\leq-\pi/4+2H_2(2)<0$ and $H_d(m)>0$, every $w_p>0$. So $\pi$ flux on every square minimizes $V(s)$. For any other pattern each square keeps its own $\Phi_p$.

\subsec{sec:bulk}{The sign-independent part \texorpdfstring{$V_0$}{V₀}, bond by bond}
No choice of signs removes $V_0$. To compute it on a grid of any size, we split it among the bonds. Each amplitude is a sum over groups $P$ of bonds,
\[
 \bra{\mathbf{x}}\bar h_s\ket{\Omega}=\sum_P c_P\prod_{(ij)\in P}s_{ij},
\]
with coefficients $c_P$ that do not depend on the signs. When the amplitude is squared, each $|c_P|^2$ comes with the square of its product of signs, which is one, so every $|c_P|^2$ is independent of the signs. The cross terms between different groups carry the fluxes. In the square above, $\{01,03\}$ and $\{12,23\}$ give $s_{01}s_{03}s_{12}s_{23}=\Phi_p$. So $V_0$ is the sum of all $|c_P|^2$. In Eq.~\eqref{eq:state-weight}, for example, the $\pi^2/8$ that adds to $V_0$ is $(\pi/4)^2$ from the group $\{01,03\}$ plus $(\pi/4)^2$ from $\{12,23\}$. We share each $|c_P|^2$ equally among the bonds of $P$. With $u_b$ the total given to bond $b$,
\begin{equation}
 V_0=\sum_bu_b .
 \label{eq:v0-sum}
\end{equation}

\begin{minipage}[c]{.305\linewidth}
\centering
\begin{tikzpicture}[x=27pt,y=-27pt]
\foreach \i in {0,...,5}{\draw[wire,line width=.6pt] (\i,0)--(\i,5) (0,\i)--(5,\i);}
\foreach \x in {0,...,5}{\foreach \y in {0,...,5}{\fill[ink!70] (\x,\y) circle (1.5pt);}}
\foreach \y in {0,...,5}{\foreach \x in {0,...,4}{
\pgfmathtruncatemacro{\pp}{min(min(\y,5-\y),2)}
\pgfmathtruncatemacro{\aa}{min(min(\x,4-\x),2)}
\pgfmathtruncatemacro{\cls}{3*\pp+\aa+1}
\ifcase\pp\def\shade{teal!15}\or\def\shade{teal!5}\or\def\shade{ink!12}\fi
\node[rectangle,rounded corners=1.5pt,draw=ink!40,fill=\shade,inner sep=1.2pt,minimum size=9pt,font=\scriptsize,text=ink] at (\x+.5,\y) {\cls};
\node[rectangle,rounded corners=1.5pt,draw=ink!40,fill=\shade,inner sep=1.2pt,minimum size=9pt,font=\scriptsize,text=ink] at (\y,\x+.5) {\cls};}}
\end{tikzpicture}
\end{minipage}\hfill
\begin{minipage}[c]{.67\linewidth}\setlength{\parskip}{4pt}
In this $6\times6$ grid, bonds with the same number have the same $u_b$.

Like $w_p$, $u_b$ depends only on the degrees of nearby qubits. It therefore matters only how far a bond is from the boundary in two directions: across the bond, whether it lies on the boundary, one row in, or farther in, and along it, whether it sits at the end of its row, next to the end, or farther in. So for any $L\geq5$, every bond belongs to one of the nine classes shown on this grid.

An $L\times L$ grid has $L$ rows of $L-1$ horizontal bonds: two rows on the boundary, two one row in and $L-4$ farther in. In each row, two bonds sit at the ends, two next to them and $L-5$ in between. The vertical bonds are counted in the same way.
\end{minipage}

\par\medskip
{\centering\small
\setlength{\tabcolsep}{2pt}
\begin{tabular*}{\linewidth}{@{\extracolsep{\fill}}lccccccccc@{}}
\toprule
Class & 1 & 2 & 3 & 4 & 5 & 6 & 7 & 8 & 9\\
\midrule
Bonds in grid & $8$ & $8$ & $4(L-5)$ & $8$ & $8$ & $4(L-5)$ & $4(L-4)$ & $4(L-4)$ & $2(L-4)(L-5)$\\
$u_b$ & $3.1146$ & $5.4004$ & $5.4412$ & $4.9686$ & $4.5885$ & $4.6024$ & $5.0206$ & $4.6160$ & $4.6303$\\
\bottomrule
\end{tabular*}\par}

\subt{Adding up the grid.}
Multiplying each $u_b$ in the table by its count and adding gives a quadratic in $L$,
\[
 V_0\simeq9.2605\,L^2-4.6240\,L-25.269 .
\]
Only class 9 has a count that grows as $L^2$, namely $2L^2$, so the coefficient of $L^2$ is $2u_9$. The rest of the paper quotes losses per bond. The grid has $M=2L(L-1)$ bonds, so $L=\bigl(1+\sqrt{1+2M}\bigr)/2$, and dividing by $M$ gives
\begin{equation}
 \frac{V_0}{M}\simeq4.6303+\frac{2.3183\sqrt{1+2M}-22.951}{M} .
 \label{eq:vzero-finite}
\end{equation}
The second term comes from the boundary and falls as $1/\sqrt M$, like the fraction of bonds near the boundary. The first term is the share of a bond deep inside the grid,
\begin{equation}
 \frac{V_0}{M}=u_9=\frac{47}{576}+\frac{7551\pi^2}{16384}\simeq4.6303 .
 \label{eq:vzero}
\end{equation}
Together with Eq.~\eqref{eq:class-sum}, Eq.~\eqref{eq:vzero-finite} gives $V$ at uniform or $\pi$ flux on any open grid with $L\geq5$. The script \emph{v0\_bonds.py} computes every $u_b$ exactly, and \emph{v0\_finite.py} checks Eq.~\eqref{eq:vzero-finite} against the exact $V_0$ of \emph{exact\_weights.py} for $L=5$ to $10$.

For $L<5$, we group bonds and squares by their local environments and sum their contributions to $V_0$ and $\sum_p w_p\Phi_p$, respectively, as shown for $L=3$ in Sec.~\ref{sec:examples}.

\subsec{sec:examples}{Interior squares and nine qubits}
Both parts together give $V$ at zero and $\pi$ flux.

\subt{Interior squares.}
An interior square belongs to class F. Row F of the table in Sec.~\ref{sec:weights} gives $w_{\rm bulk}=265\pi^2/512+1/144\simeq5.1152$, of which the two-opposite-corners column supplies $99.68\%$. With one square per two bonds and $V_0/M$ from Eq.~\eqref{eq:vzero}, $V(s)/M=V_0/M\pm w_{\rm bulk}/2$ falls from $7.18788$ at zero flux to $2.07265$ at $\pi$ flux, a $71.16\%$ reduction of the leading coherent loss at fixed drive.

\subt{Nine qubits.}
On the $3\times3$ grid all four squares are equivalent, with corner degrees $(2,3,4,3)$. Equation~\eqref{eq:weight} gives $w_p\simeq6.2298$, so at $g/|\alpha|=1.25/200$ the step $2w_p(g/\alpha)^2$ in Fig.~2(b) is $4.87\times10^{-4}$. On this grid the eight bonds on the boundary each add $3.0519$ to $V_0$ and the four bonds at the center $4.9052$, so $V_0\simeq44.036$. Hence $V=V_0\pm4w_p$ falls from $68.955$ at zero flux to $19.117$ at $\pi$ flux, a $72.28\%$ reduction.
\endgroup

\sect{sec:shape}{The flux law holds for any common pulse shape}
Section~\ref{sec:signs} assumes a flat pulse. The pulse area fixes the target state, but not how long the pulse spends at each stage. Let every bond carry the same nonnegative envelope $g(t)$ with area $\pi/4$ and duration $T$. As in Sec.~\ref{sec:variance}, $u$ is the pulse area reached so far, now $u(t)=\int_0^tg(t')\,dt'$ instead of $gt$. It rises from 0 to $\pi/4$, and since $g\geq0$ each value of $u$ is reached at a time $t(u)$. We assume that $g(t)$ changes slowly compared with $|\alpha|$, so that the Schrieffer--Wolff elimination of the $\ket{2}$ level in Sec.~\ref{sec:levels} holds adiabatically, with $g$ replaced by $g(t)$ at each instant. We also assume that each detuning follows the envelope, $\delta_i(t)=3k_ig(t)^2/\alpha$, so that the frequency shift stays canceled. Then $H_{\rm eff}(t)=g(t)K_s+[g(t)^2/\alpha]h_s$. Since the ideal generators commute at different times, the first-order correction is $-(\ii/\alpha)\int_0^Tg(t)^2e^{\ii u(t)K_s}h_se^{-\ii u(t)K_s}\,dt$. Changing the variable from $t$ to $u$, with $du=g\,dt$, gives
\begin{equation}
 -\ii\frac{\bar g}{\alpha}\int_0^{\pi/4}
 e^{\ii uK_s} h_s e^{-\ii uK_s}\,\rho(u)\,du,
 \qquad \rho(u)=\frac{g\bigl(t(u)\bigr)}{\bar g},
 \qquad \bar g=\frac{\pi}{4T},
 \label{eq:measure}
\end{equation}
where $\bar g$ is the average drive. So $\rho(u)$ is the drive at the moment the pulse area reaches $u$, relative to its average. For a flat pulse $\rho=1$.

\subt{Same formulas, new numbers.}
A shaped pulse therefore changes only the integrals of Sec.~\ref{sec:signs}: every $\int_0^{\pi/4}\cdots du$ becomes $\int_0^{\pi/4}\cdots\rho(u)\,du$, including those that define $H_d(m)$ in Eq.~\eqref{eq:H} and $C_k$. The same products of bonds interfere, so the flux law~\eqref{eq:flux-law}, the table in Sec.~\ref{sec:weights} and Eq.~\eqref{eq:weight} hold with the weighted $H_d(m)$ and $C_k$, and $(\bar g/\alpha)^2$ replaces $(g/\alpha)^2$ in Eq.~\eqref{eq:variance}.

\subt{$\pi$ flux still minimizes the loss.}
Every weighted $H_d(m)$ is positive, because its integrand and $\rho$ are. Every weighted $\Lambda_i$ stays negative, because its integrand is negative at every $u$. With $c=\cos2u$ and $r=\sin2u$, the integrand of $C_k$ for $k=2,3,4$ is $-2r^2$, $2(c^3-1)-4cr^2$ and $-12r^2c^2$ (Sec.~\ref{sec:weights}), and the outside neighbors add at most $0$, $r^2c/2$ and $r^2c^2$. So every $w_p>0$ for any common envelope, and $\pi$ flux on every square still minimizes $V(s)$.

\subt{A sine-squared pulse.}
For $g(t)=2\bar g\sin^2(\pi t/T)$, which has the area and duration of the flat pulse and twice its peak, the weighted integrals give $V_0/M\simeq15.362$ and $w_{\rm bulk}\simeq17.041$ in the bulk, against $4.630$ and $5.115$ for the flat pulse. $V/M$ falls from $23.882$ at zero flux to $6.842$ at $\pi$ flux, a $71.35\%$ reduction, against $71.16\%$ for the flat pulse. The shape changes the size of the loss but hardly the gain from $\pi$ flux. The loss is larger mainly because the drive is stronger on average: $\int_0^{\pi/4}\rho\,du=\int_0^Tg^2\,dt/\bar g$, which at fixed area and duration is smallest for a flat pulse, is 1.5 times larger here. These results exclude unequal filtering, nonadiabatic corrections to the elimination and leakage at the pulse boundaries.

\sect{sec:noise}{Decoherence and the optimal drive}
\subt{Why measure the loss as $-\ln F$ per bond?}
Let $F$ include decoherence. Fidelities of independent parts multiply, so $-\ln F$ adds. Two independent copies of an $M$-bond lattice, for example, have $2M$ bonds and fidelity $F^2$, and $-\ln(F^2)=2(-\ln F)$. Dividing by the number of bonds therefore gives a loss per bond that does not depend on lattice size when errors are local. This is Eq.~(7) of the Letter,
\[
 \epsilon(M)=-\frac{\ln F}{M},\qquad F=e^{-M\epsilon(M)} .
\]
The argument $M$ lets $\epsilon$ change with size, through the boundary or through errors correlated within a lattice. Predicting $F$ requires a model for $\epsilon(M)$.

\subt{Coherent contribution.}
The coherent fidelity $F_c$ is the fidelity left by the coherent error of Sec.~\ref{sec:variance}. At fixed $M$, Eq.~\eqref{eq:variance} gives $1-F_c=O(\lambda^2)$ with $\lambda=g/\alpha$. Thus $-\ln F_c=(1-F_c)+O(\lambda^4)$, and
\[
 -\frac{\ln F_c}{M}=\left(\frac{g}{\alpha}\right)^2\frac{V(s)}{M}+O(\lambda^3).
\]
On a large grid $V(s)/M$ approaches a constant, 7.19 at zero flux and 2.07 at $\pi$ flux (Sec.~\ref{sec:examples}), so the coherent part of $\epsilon$ no longer depends on $M$. We assume that this per-bond value still holds when the grid is so large that $1-F_c$ itself is no longer small.

\topic{The loss from decoherence}
Noise adds a second loss to $1-F_c$. To first order in the decay rates it is the integral of a loss rate $\Gamma(t)$ over the preparation,
\begin{equation}
 -\ln F\simeq (1-F_c)+\int\Gamma(t)\,dt .
 \label{eq:total-loss}
\end{equation}
We neglect mixed terms between coherent errors and noise, and higher powers of the rates.

To find $\Gamma(t)$, let $\ket{\psi(t)}$ be the noiseless state, which evolves under the Hamiltonian $H(t)$, and let $\rho(t)$ be the state with noise. Relaxation and dephasing add Lindblad terms to its equation of motion,
\[
 \dot\rho=-\ii[H,\rho]+\sum_J\mathcal D[J]\rho,\qquad
 \mathcal D[J]\rho=J\rho J^\dagger-\tfrac12\{J^\dagger J,\rho\},
\]
where each jump operator $J$ includes its rate. The overlap $\bra{\psi(t)}\rho(t)\ket{\psi(t)}$ starts at 1. When we differentiate it, the commutator cancels the change of $\ket{\psi(t)}$, which follows the same $H$, so $d\bra{\psi}\rho\ket{\psi}/dt=\sum_J\bra{\psi}\mathcal D[J]\rho\ket{\psi}$. To first order in the rates we may set $\rho=\ket{\psi}\bra{\psi}$ on the right. Then $\bra{\psi}J\rho J^\dagger\ket{\psi}=|\avg J_t|^2$ and $\bra{\psi}\{J^\dagger J,\rho\}\ket{\psi}=2\avg{J^\dagger J}_t$, where $\avg{\cdot}_t$ is the average in $\ket{\psi(t)}$. The overlap therefore falls at the rate
\begin{equation}
 \Gamma(t)=\sum_J\big(\avg{J^\dagger J}_t-|\avg J_t|^2\big),
 \label{eq:jump-rate}
\end{equation}
the variance of each jump operator in the noiseless state. Integrated over the preparation, it gives the second term of Eq.~\eqref{eq:total-loss}. A jump that leaves the state unchanged up to a factor costs nothing. For qubit $i$, relaxation has $J=a_i/\sqrt{T_{1i}}$, which empties $\ket1$ at the rate $1/T_{1i}$, and pure dephasing has $J=n_i\sqrt{2/T_{\phi i}}$, which damps the coherence between $\ket0$ and $\ket1$ at the rate $1/T_{\phi i}$. Inserting both into Eq.~\eqref{eq:jump-rate} gives
\begin{equation}
 \Gamma(t)=\sum_i\left[
 \frac{\avg{n_i}_t-|\avg{a_i}_t|^2}{T_{1i}}
 +\frac{2\var_t(n_i)}{T_{\phi i}}\right].
 \label{eq:noise-rate}
\end{equation}
Relaxation costs fidelity in proportion to how excited each qubit is, and dephasing in proportion to how uncertain its excitation is. At $t=0$ every qubit is in $\ket0$ and $\Gamma=0$. As the pulse builds the cluster state, each qubit approaches half excitation and $\Gamma$ grows. The simulations evaluate $\Gamma(t)$ on the simulated multilevel state. For the size estimates we evaluate it on the ideal qubit state during the pulse and estimate the exposure during the rotations.

Let $\gamma_1=1/T_1$ and $\gamma_\phi=2/T_\phi$, where $T_\phi^{-1}=T_2^{-1}-(2T_1)^{-1}$. For the comparison we use $T_1=50\,\mu$s and treat a 62~$\mu$s CPMG time as an effective $T_2$, so $T_\phi=163.16\,\mu$s. These values approximate the coherence times reported by Jiang \textit{et al.}~\cite{jiang}. We use a Markovian approximation for the noise under the drive. Slow noise and additional pump dephasing require separate characterization.

\topic{Decoherence during the pulse and the rotations}
We now evaluate Eq.~\eqref{eq:noise-rate} on the ideal state, first during the pulse and then during the local rotations. The result is the decoherence part of the loss per bond, $B/g+C$, given in the bulk by Eq.~(9) of the Letter.

\subt{During the pulse.}
Equation~\eqref{eq:noise-rate} needs $\avg{n_i}$ and $\var(n_i)$. In the qubit subspace $n_i=(1-Z_i)/2$ and $n_i^2=n_i$, so both follow from $\avg{Z_i}$, which the pulse changes in a simple way. Qubit $i$ starts in $\ket0$, with $\avg{Z_i}=1$. To follow $\avg{Z_i}$, we let the ideal evolution act on $Z_i$ instead of on the state, $\avg{Z_i}_t=\bra{\Omega}U_t^\dagger Z_iU_t\ket{\Omega}$, where $U_t=e^{-\ii gtK_s}=\prod_{(ij)\in E}e^{-\ii s_{ij}uX_iX_j}$, with $u=gt$, is the unitary of Eq.~\eqref{eq:signs} stopped at time $t$. Factors on bonds that do not touch qubit $i$ commute with $Z_i$ and cancel. The other $k_i$ anticommute with it, so moving $Z_i$ through one of them flips the sign of its exponent, $Z_ie^{-\ii s_{ij}uX_iX_j}=e^{\ii s_{ij}uX_iX_j}Z_i$. With $Z_i\ket{\Omega}=\ket{\Omega}$ this gives
\[
 \avg{Z_i}_t=\bra{\Omega}\prod_{j\in\mathcal N(i)}e^{2\ii s_{ij}uX_iX_j}\ket{\Omega}
 =\bra{\Omega}\prod_{j\in\mathcal N(i)}\big[\cos(2u)+\ii s_{ij}\sin(2u)X_iX_j\big]\ket{\Omega}
 =\cos^{k_i}(2u),
\]
because every other term flips at least one neighbor of $i$ and has no overlap with $\ket{\Omega}$. Hence
\begin{equation}
 \avg{n_i}=\tfrac12[1-\cos^{k_i}(2u)],\quad
 \var(n_i)=\avg{n_i}(1-\avg{n_i})=\tfrac14[1-\cos^{2k_i}(2u)],\quad \avg{a_i}=0 .
 \label{eq:populations}
\end{equation}
The last holds because the pulse creates excitations in pairs. None of the three depends on the signs, so decoherence is the same for every flux pattern.

\subt{From the rate to the loss per bond.}
The decoherence loss of each stage is its duration times its average rate. Dividing by $M$ gives the loss per bond.

During the pulse, inserting Eq.~\eqref{eq:populations} into Eq.~\eqref{eq:noise-rate} with $\gamma_1=1/T_1$ and $\gamma_\phi=2/T_\phi$ gives
\[
 \Gamma(t)=\sum_i\Big[\tfrac{\gamma_1}{2}\big(1-\cos^{k_i}2gt\big)+\tfrac{\gamma_\phi}{4}\big(1-\cos^{2k_i}2gt\big)\Big].
\]
Each qubit adds nothing at $t=0$ and $\gamma_1/2+\gamma_\phi/4$ at the end of the pulse. Over the pulse, which lasts $\tau=\pi/(4g)$, $\cos^k(2gt)$ averages to
\[
 c_k=\frac{1}{\tau}\int_0^\tau\cos^k(2gt)\,dt=\frac{2}{\pi}\int_0^{\pi/2}\cos^k v\,dv ,
\]
for example $c_4=3/8$ and $c_8=35/128$. The average rate during the pulse is therefore
\[
 \bar\Gamma_{\rm pulse}=\sum_i\Big[\tfrac{\gamma_1}{2}(1-c_{k_i})+\tfrac{\gamma_\phi}{4}(1-c_{2k_i})\Big].
\]

At the end of the pulse $\cos2g\tau=0$, so each qubit has $\avg{n_i}=1/2$, $\var(n_i)=1/4$ and $\avg{a_i}=0$: its reduced state is $\id/2$. Local rotations leave $\id/2$ unchanged, so during the rotations, which last $t_r=26$~ns, each of the $N$ qubits ($N\simeq M/2$ on a large grid) keeps losing fidelity at the end-of-pulse rate. The rate during the rotations is therefore
\[
 \Gamma_{\rm rot}=N\left(\tfrac{\gamma_1}{2}+\tfrac{\gamma_\phi}{4}\right).
\]

\subt{Adding up.}
Duration times rate, divided by $M$, gives the decoherence loss per bond,
\begin{equation}
 \frac{B}{g}=\frac{\pi}{4g}\,\frac{\bar\Gamma_{\rm pulse}}{M},\qquad
 C=t_r\,\frac{\Gamma_{\rm rot}}{M}.
 \label{eq:bc-supp}
\end{equation}
The pulse term falls as $1/g$ because a stronger drive shortens the pulse. The rotation term does not depend on $g$.

Both terms depend only on how many qubits have each degree, because decoherence acts on each qubit separately. Unlike $V_0$ in Sec.~\ref{sec:bulk}, they need no finer classes. A qubit of degree $k$ adds
\[
 b_k=\tfrac{\gamma_1}{2}(1-c_k)+\tfrac{\gamma_\phi}{4}(1-c_{2k})
\]
to $\bar\Gamma_{\rm pulse}$ and $\kappa=\gamma_1/2+\gamma_\phi/4$ to $\Gamma_{\rm rot}$. An open $L\times L$ grid has three kinds of qubits:
\smallskip

{\centering\small
\begin{tabular}{@{}lcccc@{}}
\toprule
Qubit & Qubits in grid & Degree $k$ & $c_k$, $c_{2k}$ & $b_k$\\
\midrule
Corner & $4$ & 2 & $1/2$, $3/8$ & $\gamma_1/4+5\gamma_\phi/32$\\
Edge & $4(L-2)$ & 3 & $4/(3\pi)$, $5/16$ & $(1/2-2/3\pi)\gamma_1+11\gamma_\phi/64$\\
Interior & $(L-2)^2$ & 4 & $3/8$, $35/128$ & $5\gamma_1/16+93\gamma_\phi/512$\\
\bottomrule
\end{tabular}\par}
\smallskip
Adding up the qubits, with $N=L^2$ and $M=2L(L-1)$, Eq.~\eqref{eq:bc-supp} gives for any $L$
\begin{equation}
 B=\frac{\pi\left[4b_2+4(L-2)\,b_3+(L-2)^2\,b_4\right]}{8L(L-1)},\qquad
 C=\frac{t_r\kappa L}{2(L-1)} .
 \label{eq:bc-finite}
\end{equation}
The size limits of Sec.~\ref{sec:cz} and Fig.~3(b) of the Letter use these values. As $L\to\infty$ only the interior qubits remain, $B\to\pi b_4/8$ and $C\to t_r\kappa/2$. With $\gamma_1=1/T_1$ and $\gamma_\phi=2/T_\phi$ this is Eq.~(9) of the Letter,
\begin{equation}
 B=\frac{\pi}{8}\left(\frac{5}{16T_1}+\frac{93}{256T_\phi}\right),\qquad
 C=\frac{t_r}{4}\left(\frac{1}{T_1}+\frac{1}{T_\phi}\right).
 \label{eq:bc-bulk}
\end{equation}

\topic{Separating the improvement due to signs and drive strength}
Dividing Eq.~\eqref{eq:total-loss} by $M$, with $1-F_c$ from Eq.~\eqref{eq:variance} and the decoherence loss per bond from Eq.~\eqref{eq:bc-supp}, gives Eq.~(8) of the Letter,
\begin{equation}
 \epsilon(g)\simeq
 \underbrace{\frac{V(s)}{M\alpha^2}\,g^2}_{\text{coherent loss}}
 +\underbrace{\frac{B}{g}}_{\text{pulse decoherence}}
 +\underbrace{C}_{\text{rotation loss}} .
 \label{eq:per-bond}
\end{equation}
Only the coefficient $A=V(s)/(M\alpha^2)$ of $g^2$ depends on the signs. Converting one square from zero to $\pi$ flux flips $\Phi_p$ from $+1$ to $-1$, so by the flux law~\eqref{eq:flux-law} it lowers $V(s)$ by $2w_p$ and $A$ by $2w_p/(M\alpha^2)$. At fixed $g$ it therefore saves $2w_p(g/\alpha)^2/M$ per bond. To optimize the drive, set $d\epsilon/dg=2Ag-B/g^2=0$. At the minimum $B/g_*=2Ag_*^2$, so
\begin{equation}
 g_*=(B/2A)^{1/3},\qquad
 \epsilon_*-C=3A^{1/3}(B/2)^{2/3},\qquad
 t_*-t_r=\tfrac{\pi}{4}(2A/B)^{1/3}.
\end{equation}
Let $A_{\rm u}$ and $A_\pi$ be the values of $A$ for uniform signs and for $\pi$ flux. The ratios of $t_*-t_r$ and of $\epsilon_*-C$ for $\pi$ flux versus uniform signs both equal $(A_\pi/A_{\rm u})^{1/3}\simeq0.6607$. At $|\alpha|/2\pi=200$~MHz the bulk $\pi$-flux optimum is $g_*/2\pi\simeq1.723$~MHz. At this drive the three terms of Eq.~\eqref{eq:per-bond}, coherent loss, pulse decoherence and rotation loss, give the bulk loss per bond with $\pi$ flux at its optimal drive,
\[
 \epsilon_{\pi,*}\simeq(1.538+3.075+1.698)\times10^{-4}=6.311\times10^{-4},
\]
the value quoted in the Letter. The pulse term is twice the coherent term, as it must be at the optimum. The uniform optimum gives $\epsilon_{{\rm u},*}=8.681\times10^{-4}$ at 1.138~MHz. At these optima the full sequence takes 136~ns with uniform signs and 99~ns with $\pi$ flux. Including rotations, the saving in loss per bond is $27.3\%$. At a common drive the saving is $7.4\%$ at 0.75~MHz and $18.8\%$ at 1.131~MHz.

\sect{sec:cz}{How the CZ reference is constructed}
The conventional way to prepare a cluster state is to rotate every qubit to $\ket{+}$ and then apply a CZ gate on every bond. On a square grid, the horizontal bonds split into two layers by taking every other bond along each row, and the vertical bonds into two more by taking every other bond along each column. No two bonds in a layer share a qubit, so all CZ gates in a layer run at the same time. Four layers therefore cover every bond, however many qubits the grid has. We use this sequence as the benchmark for our proposed protocol. Here we derive its loss per bond, $\epsilon_{\cz}$, so that both protocols can be compared on the same footing. On nine qubits we simulate this sequence with optimized multilevel CZ pulses (Sec.~\ref{sec:checks}). The best gates take $t_{\rm CZ}=39.8$~ns, and the simulation gives the dashed line in Fig.~3(a) of the Letter. For larger squares we treat every rotation and CZ gate as perfect and include only relaxation and dephasing during them. Ignoring the coherent errors of the CZ gates favors the CZ protocol. Below we derive the loss rate during each part of this idealized sequence.

\topic{Decoherence-only sequence}
\subt{Initial rotation.}
The sequence starts by rotating every qubit from $\ket0$ to $\ket+$ in a time $t_+$. The rotation angle $\theta$ grows linearly in time from 0 to $\pi/2$, and each qubit is in $\cos(\theta/2)\ket0+\sin(\theta/2)\ket1$. Its excited population is $p=\sin^2(\theta/2)$, and $\avg a=\sin(\theta/2)\cos(\theta/2)$ gives $|\avg a|^2=p(1-p)$. For a qubit $\var(n)=p(1-p)$. Inserting these into Eq.~\eqref{eq:noise-rate}, relaxation contributes $\gamma_1[p-p(1-p)]=\gamma_1p^2$ and dephasing contributes $\gamma_\phi p(1-p)$.

Since $\theta$ is linear in time, averaging over the rotation is averaging over $\theta$. With $p=(1-\cos\theta)/2$, $\cos\theta$ averages to $2/\pi$ and $\cos^2\theta$ and $\sin^2\theta$ to $1/2$. Hence $\avg{p^2}=3/8-1/\pi$ and $\avg{p(1-p)}=\avg{\sin^2\theta}/4=1/8$, and the average loss rate per qubit during the rotation is
\begin{equation}
 d_+=\gamma_1(3/8-1/\pi)+\gamma_\phi/8 .
\end{equation}
The $N$ qubits together lose $Nt_+d_+$.

\subt{CZ layers.}
After the rotation every qubit is in $\ket+$. The CZ gates then act in $\ell=4$ layers of duration $t_{\rm CZ}$, and in each layer a qubit takes part in at most one gate. A CZ gate is a conditional phase: during the gate the phase $\theta$ on $\ket{11}$ grows linearly from 0 to $\pi$. It never changes populations, so every qubit keeps $p=1/2$ and $\var(n)=1/4$, and dephasing costs $\gamma_\phi/4$ throughout. By Eq.~\eqref{eq:noise-rate} relaxation costs $\gamma_1(p-|\avg a|^2)$, so it depends only on the coherence $\avg a$ of the qubit, which the gates do change. Each qubit passes through three stages.

Before its first gate the qubit is still in $\ket+$, with $\avg a=1/2$, and its rate is $\gamma_1/4+\gamma_\phi/4$. During its first gate the phase acts only when the partner is excited, which happens with probability $1/2$. Hence $\avg a=(1+e^{\ii\theta})/4$, which falls from $1/2$ to 0, and $|\avg a|^2=(1+\cos\theta)/8$ averages to $1/8$ over the gate. The rate during the first gate is
\[
 d_1=\gamma_1\big(\tfrac12-\tfrac18\big)+\tfrac{\gamma_\phi}{4}=\tfrac{3\gamma_1}{8}+\tfrac{\gamma_\phi}{4}.
\]
After its first gate $\avg a=0$, and later gates, which only add phases, keep it zero. The qubit is then in $\id/2$, as during the rotations of Sec.~\ref{sec:noise}, and its rate is $\kappa=\gamma_1/2+\gamma_\phi/4$.

A qubit whose first gate is in the first layer therefore loses $t_{\rm CZ}[d_1+(\ell-1)\kappa]$. A qubit whose first gate comes one layer late spends that layer in $\ket+$ instead of at rate $\kappa$, which saves $(\kappa-\gamma_1/4-\gamma_\phi/4)\,t_{\rm CZ}=\gamma_1t_{\rm CZ}/4$. Let $n_{\rm late}$ count these qubits. Adding the rotation loss $Nt_+d_+$ and dividing by $M$ gives
\begin{equation}
 \epsilon_{\cz}=\frac{N}{M}\big[t_+d_++t_{\rm CZ}(d_1+(\ell-1)\kappa)\big]
 -\frac{n_{\rm late}}{M}\frac{\gamma_1t_{\rm CZ}}{4}.
 \label{eq:czloss}
\end{equation}
With two horizontal layers followed by two vertical ones, the first layer reaches every qubit on even $L\times L$ grids. On odd grids one column waits, so $n_{\rm late}=L$.

\begin{table}[t]
\centering
\caption{\label{tab:sizes}Largest square with $F\ge0.8$, using the indicated drive or CZ layer time $t_{\rm CZ}$ at all sizes. The two fidelity columns are the last passing square and the next larger square. Loss per bond is the bulk value in units of $10^{-4}$.}
\smallskip
\begin{tabular}{lrrrr}
\toprule
Protocol & Loss & Qubits & $F(L)$ & $F(L+1)$\\
\midrule
CZ, 39.8~ns &10.11&100&0.8169&0.7847\\
Uniform, 1.138~MHz &8.68&121&0.8163&0.7848\\
$\pi$ flux, 1.138~MHz &7.02&144&0.8204&0.7924\\
$\pi$ flux, 1.723~MHz &6.31&169&0.8118&0.7848\\
\midrule
CZ, 28~ns &7.18&144&0.8132&0.7860\\
CZ, 24~ns &6.18&169&0.8127&0.7848\\
\bottomrule
\end{tabular}
\end{table}

\topic{When does our protocol beat CZ?}
Shorter CZ gates make the CZ sequence both faster and less lossy. We therefore find the layer duration $t_{\rm CZ}$ at which CZ ties with our protocol, once in total preparation time and once in loss per bond. In the bulk $N/M=1/2$ and no qubit waits, so Eq.~\eqref{eq:czloss} becomes
\[
 \epsilon_{\cz}=\tfrac12\big[t_+d_++t_{\rm CZ}(d_1+3\kappa)\big],
\]
with an initial rotation of $t_+=15.915$~ns. At $t_{\rm CZ}=39.8$~ns this gives $1.011\times10^{-3}$ per bond. The CZ sequence takes $t_++4t_{\rm CZ}$. Our protocol with $\pi$ flux at its optimal drive takes $t_\pi=t_r+\pi/(4g_*)=98.56$~ns and loses $\epsilon_{\pi,*}=6.311\times10^{-4}$ per bond (Sec.~\ref{sec:noise}). Setting $t_++4t_{\rm CZ}=t_\pi$ and $\epsilon_{\cz}=\epsilon_{\pi,*}$ gives the break-even layer durations
\begin{equation}
 t_{\rm CZ}^{(t)}=\frac{t_\pi-t_+}{4},\qquad
 t_{\rm CZ}^{(\epsilon)}=\frac{2\epsilon_{\pi,*}-t_+d_+}{d_1+3\kappa},
\end{equation}
which are 20.66 and 24.52~ns. For CZ layers longer than 20.66~ns our protocol is faster, and for layers longer than 24.52~ns it also gives a higher fidelity, because it loses less per bond [Fig.~3(c) of the Letter]. The single-qubit rotations $V_i$ of Eq.~\eqref{eq:localrotations} that end our protocol take $t_r=26$~ns, whereas the rotation to $\ket+$ that starts the CZ sequence takes $t_+=15.9$~ns. If both use 15.9~ns, $t_\pi=88.48$~ns and the break-even layers fall to 18.14 and 21.87~ns. Table~\ref{tab:sizes} gives the size limits for the 24~ns active gate of Ref.~\cite{chen} and for its 28~ns interaction time including padding (Appendix F of Ref.~\cite{chen}).

\topic{How large a cluster can each protocol prepare?}
We use the loss per bond of each protocol to find the largest open $L\times L$ grid it can prepare with $F=\exp(-M\epsilon)\ge0.8$. On each grid we use that grid's own losses, $V(s)$ computed on the grid with $B$ and $C$ from Eq.~\eqref{eq:bc-finite} for our protocol and Eq.~\eqref{eq:czloss} for CZ, and keep the drive or $t_{\rm CZ}$ the same at all sizes. Table~\ref{tab:sizes} lists the results. With $t_{\rm CZ}=39.8$~ns the largest grid has 100 qubits. Our protocol reaches 121 with uniform signs, 144 with $\pi$ flux at the same drive and 169 with $\pi$ flux at its own optimal drive. CZ needs 28~ns layers to reach 144 qubits and 24~ns layers to reach 169.

The bulk losses show where the gain over CZ at $t_{\rm CZ}=39.8$~ns comes from. Optimized $\pi$ flux loses $3.80\times10^{-4}$ less per bond. Of this, $1.43\times10^{-4}$ comes from the simultaneous pulse with uniform signs, $1.66\times10^{-4}$ from $\pi$ flux at the same drive and $0.71\times10^{-4}$ from the stronger drive that $\pi$ flux allows.

The size limits are sensitive to small changes in the loss. The 169-qubit $\pi$-flux grid has $F=0.8118$. An extra $\ln(0.811762/0.8)/312=4.68\times10^{-5}$ per bond, 7\% of its loss, would bring it to 80\% and cost a whole row and column. This is far less than the $3.80\times10^{-4}$ per bond by which $\pi$ flux beats CZ at $t_{\rm CZ}=39.8$~ns, so such a change can shift the size limits but not the ordering of the protocols.

\sect{sec:checks}{Simulations and comparison with the model}
The nine-qubit results in Figs.~2(b), 2(c), 3(a) and 3(d) of the Letter come from simulations of transmons driven by filtered controls. Here we describe these simulations, check their numerical accuracy and compare them with the loss model of Sec.~\ref{sec:noise}.

\subt{Hamiltonian.}
The simulations integrate
\begin{equation}
\begin{aligned}
 H(t)={}&\sum_i\Big[\frac{\alpha_i}{2}n_i(n_i-1)+\Delta_i(t)\,n_i+\Omega_i(t)\,a_i^\dagger+\Omega_i^*(t)\,a_i\Big]\\
 &+\sum_{(ij)\in E}\Big[J(t)\,e_{ij}\,a_i^\dagger a_j+P(t)\,p_{ij}\,a_i^\dagger a_j^\dagger+\text{h.c.}+\zeta_{ij}\,n_in_j\Big],
\end{aligned}
 \label{eq:sim}
\end{equation}
with all parameters given as frequencies. The filtered exchange and squeezing envelopes $J(t)$ and $P(t)$ both equal $g$ during the pulse. The detunings $\Delta_i(t)$ supply $\delta_i=3k_ig^2/\alpha$ of Sec.~\ref{sec:levels} during the pulse, and the local drives $\Omega_i(t)$ perform the rotations. The nominal parameters are $\alpha_i=\alpha$, $e_{ij}=p_{ij}=s_{ij}$ and $\zeta_{ij}=0$, for which Eq.~\eqref{eq:sim} reduces during the pulse to Eq.~(1) of the Letter. Section~\ref{sec:robust} changes these parameters to test robustness.

\subt{Controls.}
The controls are sampled every 1~ns and smoothed by Gaussian filters, at 100~MHz on $J$, $P$ and $\Delta_i$ and at 300~MHz on $\Omega_i$. The local controls $\Omega_i$ and $\Delta_i$ are the same for both sign patterns. In the simulations the entangling pulse is followed by 28~ns for the single-qubit rotations $V_i$ of Eq.~\eqref{eq:localrotations}, so each sequence in Table~\ref{tab:replay} lasts $\pi/(4g)+28$~ns, for example $100+28=128$~ns at $g/2\pi=1.25$~MHz. The loss model assumes that the rotations take $t_r=26$~ns.

The controls were calibrated for $\alpha/2\pi=+200$~MHz, whereas transmons have $\alpha<0$. Replacing $H(t)$ by $-H(t)^*$ reverses the sign of $\alpha$ and gives the corresponding controls. It replaces the final state by its complex conjugate, which has the same fidelity because the target state below is real.

\subt{Propagation.}
In each time step of $\Delta t=0.5$~ns we apply $e^{-\ii H\Delta t}$ to the incoming state $v_0$ by summing its Taylor series, adding terms $v_j=-\ii H\Delta t\,v_{j-1}/j$ until $\|v_j\|^2<10^{-30}$. We check that this happens within 64 terms.

\subt{Target and fidelity.}
Because the local controls are the same for both sign patterns, with $\pi$ flux they apply the rotations $V_i$ of uniform signs. By Eq.~\eqref{eq:localrotations}, each reversed bond at qubit $i$ changes $V_i$ by $Z_i$, up to a phase. The ideal sequence therefore prepares the cluster state with an extra $Z_i$ on every qubit that has an odd number of reversed bonds, $\prod_iZ_i^{b_i}\ket{G}$, where $b_i\in\{0,1\}$ is that parity. These $Z$ operations can be tracked in software, and we use this state as the target. Its amplitude on the computational basis state $\ket{\mathbf{x}}$ is $2^{-N/2}(-1)^{\eta(\mathbf{x})}$, with $\eta(\mathbf{x})=\sum_{(ij)\in E}x_i x_j+\sum_i b_i x_i$, and it has no amplitude on states with a transmon outside its qubit levels. The coherent fidelity $F_c$ is the squared overlap of the final state with this target, with no postselection. With $P$ the projector onto the qubit levels, the leakage is $1-\avg P$ and the rest of the coherent loss is $\avg P-F_c$. To include relaxation and dephasing we integrate the rate $\Gamma$ of Eq.~\eqref{eq:noise-rate} along the simulated state and add it to $1-F_c$, as in Eq.~\eqref{eq:total-loss}.

\subt{Convergence.}
We check the number of levels and the time step on the $2\times2$ and $2\times3$ grids, with one and two squares. At $g/2\pi=1.25$~MHz, with three levels and 0.5~ns steps, $\pi$ flux lowers the coherent infidelity by $2.04\times10^{-4}$ and $7.19\times10^{-4}$. Five levels and 0.25~ns steps change these drops by 1.1\% and 0.7\%, and at 0.25~ns four and five levels agree within $5\times10^{-6}$. On $2\times2$ the first-order treatment of decoherence above agrees with a full three-level Lindblad simulation within 0.3\% for both sign patterns at all three drives. These checks use small grids and do not test the extrapolation of the model to 169 qubits.

\subt{Comparison with the model.}
Table~\ref{tab:replay} compares the nine-qubit simulations with the loss model at the three drives of Fig.~3(a) of the Letter. The coherent column is the simulated $1-F_c$, leakage included. The simulated column adds relaxation and dephasing as described above. The model column is $1-e^{-M\epsilon}$ with $\epsilon$ from Eq.~\eqref{eq:per-bond}, using $V(s)$ of the $3\times3$ grid and $B$ and $C$ from Eq.~\eqref{eq:bc-finite} at the same drive. Model and simulation agree within 0.13\% with uniform signs, and within 0.33\%, 1.27\% and 3.13\% with $\pi$ flux at the three drives. The model omits the population that ends outside the qubit levels, $8\times10^{-5}$ to $3.1\times10^{-4}$ in these runs. With $\pi$ flux at the two stronger drives this accounts for nearly all of the difference.

\begin{table}[ht!]
\centering
\caption{\label{tab:replay}Infidelities of the $3\times3$ grid, in percent. Coherent is the simulation without relaxation and dephasing, simulated adds them, and model is the loss model at the same drive.}
\smallskip
\begin{tabular}{lrrrrr}
\toprule
Signs & $g/2\pi$ (MHz) & Time (ns)& Coherent & Simulated & Model\\
\midrule
Uniform &1.2500&128&0.2737&1.2444&1.2432\\
$\pi$ flux &1.2500&128&0.0834&1.0542&1.0507\\
Uniform &1.7678&99&0.5390&1.3153&1.3137\\
$\pi$ flux &1.7678&99&0.1643&0.9406&0.9286\\
Uniform &2.5000&78&1.0736&1.7068&1.7064\\
$\pi$ flux &2.5000&78&0.3351&0.9683&0.9379\\
\bottomrule
\end{tabular}
\end{table}

\subt{CZ reference.}
For the CZ reference we first design one CZ gate on two transmons. Both follow Eq.~\eqref{eq:sim} with no squeezing, $P=0$. During the gate the pair has a tunable exchange $J(t)$, capped at $|J(t)|\leq J_{\max}=|\alpha|/20$, so $J_{\max}/2\pi=10$~MHz and $1/J_{\max}=15.9$~ns, and each qubit has its own detuning $\Delta_i(t)$ and drive $\Omega_i(t)$. For each gate duration from 23.9 to 63.7~ns, we optimize $J(t)$, $\Delta_i(t)$ and $\Omega_i(t)$, starting from 16 random pulses, and keep the best gate. With relaxation and dephasing at the coherence times of Sec.~\ref{sec:noise}, the gate error (process infidelity) is lowest at 39.8~ns, 0.12\%, so we use $t_{\rm CZ}=39.8$~ns. Shorter gates are not yet accurate: without noise the error is 0.85\% at 35.8~ns, against 0.016\% at 39.8~ns. Longer gates lose more to relaxation and dephasing.

We then simulate the whole sequence on the $3\times3$ grid with four levels per transmon: a 15.9~ns rotation of every qubit to $\ket+$, followed by four layers of these gates. The infidelity of the final cluster state is 2.115\% with 39.8~ns gates, 175~ns in total, which is the CZ value in Fig.~3(a) of the Letter. With 47.7~ns gates it is 2.156\%, so the choice of duration barely matters. We neglect crosstalk between gates that run at the same time. The archive contains the scan over durations (\emph{cz\_durations.csv}) and the pulses of the nine-qubit simulation (\emph{cz\_inputs.json}).

\sect{sec:robust}{Robustness of the comparison}
We test whether the advantage of $\pi$ flux survives four changes to the parameters of the simulated Hamiltonian, Eq.~\eqref{eq:sim}. First, the detunings. During the pulse qubit $i$ is detuned by $\Delta_i=3k_ig^2/\alpha$, where $k_i$ is its number of neighbors. This cancels the average frequency shift from virtual transitions to $\ket{2}$ (Sec.~\ref{sec:levels}), but a slightly different $\Delta_i$ might give a lower loss, and the best value of $\Delta_i$ might differ between the two sign patterns. We therefore replace the factor 3 by a free number $\eta_2$, $\eta_3$ or $\eta_4$ for qubits with two, three or four neighbors, so that $\Delta_i=\eta_{k_i}k_ig^2/\alpha$, and choose these numbers separately for uniform signs and for $\pi$ flux. Second, static control errors give $e_{ij}$, $p_{ij}$, $\Delta_i$, $\zeta_{ij}$, $\alpha_i$ and the decay rates small random offsets. Third, a phase error on the reversed bonds sets $e_{ij}=-e^{\ii\Delta\varphi}$ on those bonds. Fourth, a residual cross-Kerr coupling between neighbors, which parametric pumping can produce, adds $\zeta n_in_j$ on every bond, that is, sets $\zeta_{ij}=\zeta$ in Eq.~\eqref{eq:sim}. It shifts the frequency of qubit $i$ by $\zeta$ whenever neighbor $j$ is excited. The static and phase errors are simulated on nine qubits. The detunings and the residual coupling are evaluated with the loss model in the bulk and on the $13\times13$ grid, and the detunings are also optimized in the nine-qubit simulations.

The bulk and $13\times13$ results are too large to simulate and come from the loss model instead. Inserting $\Delta_i=\eta_{k_i}k_ig^2/\alpha$ and $\zeta_{ij}=\zeta$ into Eq.~\eqref{eq:sim} and eliminating $\ket{2}$ as in Sec.~\ref{sec:levels} gives
\[
 h_s=\sum_i(\eta_{k_i}-2)k_in_i+(z-2)\sum_{(ij)\in E}n_in_j
 -4\sum_i n_i\!\!\sum_{\substack{j,l\in\mathcal N(i)\\j<l}}\!\!s_{ij}s_{il}X_jX_l,
\]
with $z=\zeta\alpha/g^2$. At $\eta_k=3$ and $z=0$ this is Eq.~\eqref{eq:hs}. Only the two sign-independent coefficients change. We evaluate $V(s)$ with this $h_s$ exactly as in Sec.~\ref{sec:signs}, on periodic grids for the bulk and on the open $13\times13$ grid. It is quadratic in $\eta_k$ and $z$, so the best detunings for a given $z$ follow from a linear least-squares fit.

\topic{Is the comparison fair to uniform signs?}
All main results use the same detunings, $\eta_k=3$, for both sign patterns. A different choice might suit uniform signs better and shrink the advantage of $\pi$ flux. Here each pattern gets its own best $\eta_k$, with nothing else changed. With these values $\pi$ flux still removes 70.6\% of the coherent loss in the bulk, against 71.2\% with $\eta_k=3$, and on open grids the size limits stay at 121 and 169 qubits. In the nine-qubit simulations, with $\eta_k$ optimized for each pattern by a Nelder--Mead search, $\pi$ flux gives about 2.5 times lower coherent infidelity at all three drives, against 3.2 to 3.3 times with $\eta_k=3$ (Table~\ref{tab:replay}).

\topic{Static control errors}
On nine qubits at drive strength $g/2\pi=1.25$~MHz, we give the parameters of Eq.~\eqref{eq:sim} small random errors that stay fixed during the sequence, simulate the same errors with both sign patterns without recalibrating, and repeat this for 64 random draws. The tone errors enter as $e_{ij}=s_{ij}(1+\lambda_{ij})e^{\ii\theta_{ij}}$ and $p_{ij}=s_{ij}(1+\lambda'_{ij})e^{\ii\theta'_{ij}}$. We use three kinds of draws, the rows of Table~\ref{tab:disorder}.

\emph{Independent errors.} Each error is drawn separately for every bond or site from a normal distribution centered on zero. The amplitudes of the exchange and squeezing tones are then typically off by 0.5\% ($\lambda_{ij}$ and $\lambda'_{ij}$), their phases by $0.5^\circ$ ($\theta_{ij}$ and $\theta'_{ij}$), each $\Delta_i$ and $\zeta_{ij}$ by 10~kHz, each $\alpha_i$ by 5~MHz, and the relaxation and dephasing rates of each site by 10\%. These are the standard deviations, so about two thirds of the draws fall within them.

\emph{Correlated errors.} Here the tone errors share a part common to all bonds, as a calibration drift would cause. Write the independent amplitude error as $\lambda_{ij}=0.005\,x_{ij}$, where $x_{ij}$ is a random number drawn for each bond from a normal distribution centered on zero with standard deviation 1. The correlated one is $\lambda_{ij}=0.005\,(x_{ij}+y)/\sqrt{2}$, where $y$ is one more such number, shared by all bonds. The same holds for $\theta_{ij}$, $\lambda'_{ij}$ and $\theta'_{ij}$, each with its own $y$. Each error keeps its typical size, but the errors on any two bonds now have correlation $1/2$.

\emph{Doubled errors.} These are drawn like the independent errors but are typically twice as large: 1\% in the tone amplitudes, $1^\circ$ in their phases, 20~kHz in $\Delta_i$ and $\zeta_{ij}$, 10~MHz in $\alpha_i$ and 20\% in the decay rates.

\begin{table}[h!]
\centering
\caption{\label{tab:disorder}Median infidelity of the $3\times3$ grid at $g/2\pi=1.25$~MHz over 64 random draws, and the number of draws in which $\pi$ flux has the lower infidelity. The first row has no errors. All three kinds of draws use the same random numbers.}
\smallskip
\begin{tabular}{lrrr}
\toprule
Errors & Uniform & $\pi$ flux & Lower with flux\\
\midrule
None &1.244\%&1.054\%&---\\
Independent &1.310\%&1.121\%&64/64\\
Correlated &1.301\%&1.117\%&64/64\\
Doubled &1.511\%&1.309\%&64/64\\
\bottomrule
\end{tabular}
\end{table}
In every draw of all three kinds $\pi$ flux has the lower infidelity. The median gap, 0.18 to 0.20 percentage points, matches the 0.19 points without errors (first row), so errors of this size raise both infidelities alike and leave the advantage intact. The advantage is less robust where it is smaller. On $2\times2$, where $\pi$ flux gains only 0.02 points without errors, doubled errors leave flux with the lower infidelity in only 78 of 128 draws.

\topic{A common exchange-phase offset}
Figure~3(d) of the Letter sets $e_{ij}=-e^{\ii\Delta\varphi}$ on the two reversed bonds and leaves $p_{ij}$ unchanged, on nine qubits at drive strength $g/2\pi=1.25$~MHz. Uniform signs reverse no bonds and are unaffected. The $\pi$-flux infidelity rises in proportion to $\sin^2\Delta\varphi$, by 0.20 percentage points at $5^\circ$, and reaches the uniform value at $4.85^\circ$.

\topic{Residual coupling and the 169-qubit prediction}
We set $\zeta_{ij}=\zeta$ on every bond in Eq.~\eqref{eq:sim} and ask two questions. Does $\pi$ flux still beat uniform signs? And does the $13\times13$ grid of 169 qubits still reach the fidelity of 80\% used for the size limits in Sec.~\ref{sec:cz}? Positive $z$ means a coupling with the same sign as the anharmonicity. At the $\pi$-flux drive $g/2\pi=1.723$~MHz and $|\zeta|/2\pi=100$~kHz, $|z|=6.74$.

The first question is answered in the bulk. With the nominal detunings, $\pi$ flux removes only 17\% of the coherent loss for positive $z$, against 71.2\% without residual coupling, and 68\% for negative $z$. Optimizing the detunings for each pattern restores 63\% and 65\%, so $\pi$ flux still clearly beats uniform signs.

\begin{figure}[ht!]
\centering
\includegraphics[width=.74\linewidth]{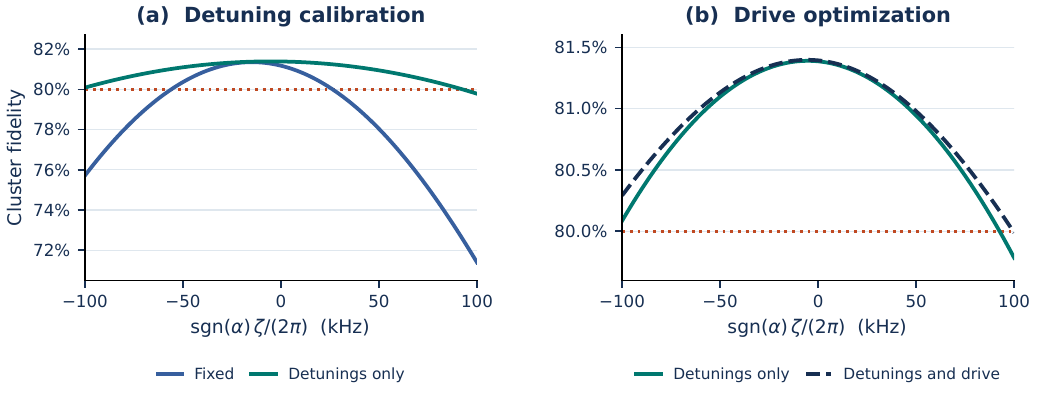}
\caption{\label{fig:residual}Fidelity of a $13\times13$ cluster with $\pi$ flux against the residual coupling $\zeta$. The dotted line marks 80\%. (a) At the nominal bulk drive, optimizing the detunings by degree recovers most of the loss. (b) Optimizing the drive as well adds little. The vertical scale is expanded in (b).}
\end{figure}

Figure~\ref{fig:residual} answers the second question. It shows the fidelity of the $13\times13$ grid with $\pi$ flux against $\zeta$, computed with $V(s)$ on that grid and the finite-grid decoherence terms of Eq.~\eqref{eq:bc-finite}. For positive $z$ at 100~kHz the fidelity falls from 81.18\% without residual coupling to 71.39\% with the nominal detunings [panel (a)]. Optimizing the detunings by degree raises it to 79.78\%. Optimizing the drive for this grid as well gives 79.99\% [panel (b)], whereas the size comparison of Sec.~\ref{sec:cz} keeps the bulk drive fixed. A residual coupling of 100~kHz with the sign of $\alpha$ therefore brings the 169-qubit grid to the 80\% threshold, within the accuracy of this model.

The calculation assumes a static residual coupling during the pulse. It does not establish that a given coupler can provide the two tones with such a small residual coupling.

\sect{sec:shots}{Testing interference on nine sites}
The five settings in Fig.~2(b) use the same pulse and two reversed bonds throughout. Table~\ref{tab:flips} specifies the bonds for sites numbered 0 through 8 in row order. We evaluate each setting in its own frame using Eq.~\eqref{eq:target}. Each added square with $\pi$ flux lowers the coherent infidelity by about $4.76\times10^{-4}$. The total variation of the leakage is below $8\times10^{-8}$.

\begin{table}[H]
\centering
\caption{\label{tab:flips}Filtered $3\times3$ sequences at drive strength $g/2\pi=1.25$~MHz and 128~ns. The coherent loss includes leakage. The final column also includes first-order relaxation and dephasing.}
\smallskip
\begin{tabular}{crrrr}
\toprule
Squares at $\pi$ & Reversed bonds & Coherent (\%) & Leakage (\%) & Total (\%)\\
\midrule
0 & $(0,1),(0,3)$ &0.27366&0.007756&1.24440\\
1 & $(0,1),(1,4)$ &0.22611&0.007758&1.19685\\
2 & $(0,1),(1,2)$ &0.17856&0.007760&1.14930\\
3 & $(0,1),(4,5)$ &0.13099&0.007762&1.10172\\
4 & $(1,4),(4,7)$ &0.08345&0.007764&1.05418\\
\bottomrule
\end{tabular}
\end{table}